\documentclass[a4paper,onecolumn,11pt,unpublished,nopdfoutputerror]{quantumarticle}

\usepackage[T1]{fontenc}
\usepackage{mathtools,amssymb,amsthm}
\mathtoolsset{showonlyrefs}
\newtheorem{theorem}{Theorem}
\newtheorem{proposition}[theorem]{Proposition}
\newtheorem{corollary}[theorem]{Corollary}

\usepackage{tikz}
\usetikzlibrary{arrows.meta,calc,fit,shapes.multipart}
\usepackage{pdflscape,caption,adjustbox}
\usepackage{hyperref}
\hypersetup{colorlinks=true,linkcolor=blue,citecolor=blue,urlcolor=blue}

\definecolor{r21orange}{HTML}{D9792C}
\definecolor{r21orangehead}{HTML}{F7DBC6}
\definecolor{r21orangepale}{HTML}{FFF9F3}
\definecolor{r21teal}{HTML}{167A88}
\definecolor{r21tealhead}{HTML}{CEEDEA}
\definecolor{r21tealpale}{HTML}{F5FCFB}
\definecolor{r21ink}{HTML}{18252B}
\definecolor{tealpath}{HTML}{117B83}
\definecolor{orangepath}{HTML}{D47735}

\newcommand{\RBox}[6]{%
 \node[rectangle split,rectangle split parts=2,
   rectangle split part fill={#1head,#1pale},
   draw=#1,line width=1.05pt,rounded corners=1.5mm,
   anchor=north west,align=center,text width=#4,
   inner xsep=3mm,inner ysep=2mm,
   font=\fontsize{10.7}{13}\selectfont]
   (#2) at #3
   {{\bfseries\fontsize{12}{14}\selectfont #5}
    \nodepart{two}#6};
}

\begin{document}

\title{Exact Rigidity of Optimal $(n,n-1)$ Quantum Random Access Codes}

\author{Takayuki Suzuki}
\affiliation{Intellectual Property \& Technology Strategy Division, SCSK Corporation, Koto, Tokyo 135-8110, Japan}

\maketitle

\begin{abstract}
Does optimal readout performance in a quantum random access code (QRAC) uniquely determine its encoding states and measurements up to equivalence?
For every $n\ge2$, we prove that if a fixed $(n,n-1)$-QRAC strategy of dimension at most $2^{n-1}$ attains the optimal average bias $\sqrt{1-1/n}$, then a single unitary maps all encoding states and binary readout measurements of the canonical Clifford construction to their counterparts in that strategy while preserving the input and query labels.
The proof determines the Gram matrix up to independent phase choices
for the encoding state vectors by combining a pretty-good measurement
bound with cancellation relations on the square faces of the hypercube.
With one fewer qubit for encoding, the conclusion changes.
For every $n\ge4$, we construct a continuous family of pairwise inequivalent optimal $(n,n-2)$-QRACs that give identical conditional output distributions for every input and every query.
\end{abstract}

\section{Introduction}
\label{sec:introduction}

A quantum random access code (QRAC) is a scheme that encodes a string of classical bits into a smaller number of qubits and allows a single bit specified after encoding to be recovered probabilistically \cite{ambainis2002,nayak1999}.
QRACs formalize a fundamental question in quantum information theory: how much classical information can be compressed in a finite-dimensional quantum system, and how much of that information can be retrieved by measurement.

In addition to providing a model of information compression, a QRAC is a standard prepare-and-measure task for studying the input--output correlations that finite-dimensional quantum systems can generate.
QRAC performance is closely related to dimension witnessing, which constrains the dimension of the communicated system from observed statistics \cite{gallego2010}, semi-device-independent randomness certification \cite{li2012}, and self-testing, which identifies the structure of state preparations and measurements \cite{tavakoli2018,navascues2023}.
QRAC encodings have also been used to construct quantum relaxations for combinatorial optimization in quantum random access optimization (QRAO) \cite{fuller2024,teramoto2023,suzuki2026decoder}.
These connections make it important to understand both the achievable performance and the structure of the states and measurements that realize it.

This paper addresses the problem of rigidity, namely, whether the strategy that achieves optimal performance is essentially unique.
For an integer $n\ge2$, we consider an $(n,n-1)$-QRAC that encodes $n$ bits into at most $n-1$ qubits.
For a decoding success probability $p$, we define the bias as $2p-1$.
For uniformly chosen input strings and bit positions,
the optimal average bias is $\beta_\star:=\sqrt{1-1/n}$.
Suzuki \cite{suzuki2026} and Kondo et al.\ \cite{kondo2026} gave explicit constructions of states and measurements that realize this value, and Tan and Jafar \cite{tan2026} proved a matching upper bound.
However, determining the optimal value and classifying all strategies that attain it are distinct problems.

Related results on the identification of QRAC states and measurements
are known in several settings.
For the $(2,1)$-QRAC, Tavakoli et al.\ \cite{tavakoli2018} gave robust self-testing bounds for the prepared states and measurements when the average success probability is close to optimal.
Essayag and Zabokritskiy \cite{essayag2026} classified optimal three-bit codes that hide the parity $x_1\oplus x_2\oplus x_3$ of all three input bits in arbitrary finite dimension.
In work carried out independently and concurrently with ours, they extended this classification to codes that hide the parity $x_1\oplus\cdots\oplus x_n$ of the entire input for every $n\ge2$ \cite{essayag2026b}.
Here, we bound the communication dimension by $2^{n-1}$ and ask whether optimality of the average bias alone suffices to identify the encoding states and decoding measurements, without assuming that the encoding hides the full input parity.

To answer this question, we prove exact rigidity of optimal $(n,n-1)$-QRACs (Theorem~\ref{thm:exact-rigidity}).
For any $n\ge2$, suppose that a fixed strategy---consisting of one family of encoding states and one family of bit measurements---satisfies the dimension constraint $\dim\mathcal H\le2^{n-1}$ and attains the optimal average bias $\bar b=\beta_\star$.
Then there exists a single unitary map that takes every encoding state and bit measurement of the canonical Clifford strategy to the corresponding state and measurement of the given strategy, preserving the labels of the input strings and bit positions.
Under this dimension constraint, there is no need to assume that the encoding states are pure, that the measurements are projective, or that the success probability is uniform across input strings and bit positions.
All three properties follow from optimality of the average bias.

In contrast, for every $n\ge4$, the $(n,n-2)$-QRAC, which uses one fewer qubit for encoding, admits a continuous family of pairwise inequivalent optimal fixed strategies that produce identical conditional output distributions for every input string and bit position (Theorem~\ref{thm:nm2-identical-statistics}).
By generalizing the angle configuration of Akibue et al.\ \cite{akibue2026}, we vary the magnitudes of the overlaps between
states whose inputs differ in two positions, while preserving the
success probability for every input and every queried bit.
From these overlaps we construct an invariant under strategy
equivalence that distinguishes distinct parameter values.

In the proof of exact rigidity, we use the pretty-good measurement (PGM) \cite{hausladen1994,eldar2001,barnum2002} for identifying the entire input string as an auxiliary measurement. This measurement is determined by the family of encoding states.
First, we derive the equality conditions for the binary PGM square law corresponding to Renes's performance bound for the PGM \cite{renes2017}.
Next, using equality at each step in the optimality chain, we show that the dimension bound is saturated and that the PGM can only decode the input as a string at Hamming distance at most $1$ from it.
These conditions imply that all encoding states are pure and that the state vectors associated with even-parity inputs and those associated with odd-parity inputs each form an orthonormal basis of the code space.
Together, the state vectors from these two bases form a unit-norm tight frame.
In particular, every optimal strategy hides the parity of the entire input, so the classification of~\cite{essayag2026b} also applies in our setting (see the Remark in Sec.~\ref{sec:exact_rigidity}).

We further show from the equality conditions for the binary PGM square law that the absolute value of the inner product between state vectors corresponding to adjacent vertices of the hypercube is $1/\sqrt n$.
Using the cancellation relation on each square face, we can choose the phases of the state vectors at each vertex so that their Gram matrix matches that of the canonical construction.
From this equality of Gram matrices, we construct a single unitary map relating the two families of states.
We then use the equality conditions relating the bit operators to the observables to show that the same map also relates the two families of bit measurements.
While our rigidity theorem addresses exact optimality of the average bias, quantifying the distance from the canonical Clifford strategy in terms of the gap from $\beta_\star$ remains an open problem.

This paper is organized as follows.
Section~\ref{sec:setup} formulates the QRAC task, introduces the canonical Clifford construction and equivalence of strategies, and states the two main theorems.
Section~\ref{sec:binary_pgm_square_law} introduces the full PGM,
derives the equality conditions for the binary PGM square law,
and establishes the optimality chain.
Section~\ref{sec:exact_rigidity} uses the equality conditions to determine the tight frame structure and the Gram matrix, and proves the exact rigidity theorem by identifying the families of states and measurements simultaneously.
Section~\ref{sec:discussion} discusses which states and measurements can be identified from optimality of the average bias, how to interpret the rigidity result when shared randomness is allowed, the nonuniqueness of optimal $(n,n-2)$-QRAC strategies, and stability near the optimal value.
The appendices contain technical preliminaries and supplementary calculations, as well as the construction and proof for Theorem~\ref{thm:nm2-identical-statistics}.

\section{QRAC Setup and Main Theorems}
\label{sec:setup}

\subsection{Communication Task and Average QRAC Bias}
\label{subsec:task_score}

For an integer $n\ge2$, we consider a QRAC that encodes a classical $n$-bit string into at most $n-1$ qubits. Alice receives an input $x=(x_1,\ldots,x_n)\in\{0,1\}^n$, prepares the corresponding density operator $\rho_x\in\mathcal D(\mathcal H)$, and sends it to Bob. Here, $\mathcal H$ denotes the Hilbert space of the quantum system received by Bob. After receiving the state, Bob is given an index $i\in[n]:=\{1,\ldots,n\}$ and estimates the corresponding bit $x_i$.
We impose the dimension constraint $\dim\mathcal H\le d:=2^{n-1}$ and let $N:=2^n$ denote the total number of input strings. We refer to this setting as an $(n,n-1)$-QRAC.

To evaluate the average performance, we choose the input string $x$ and the bit position $i$ independently and uniformly from $\{0,1\}^n$ and $[n]$, respectively.
To decode the $i$th bit, Bob uses a binary positive operator-valued measure (POVM) $\{M_{0|i},M_{1|i}\}$.
We denote the measurement outcome by the random variable $Y\in\{0,1\}$ and use its value as the estimate of $x_i$.
For a fixed input $x$ and bit position $i$, the conditional distribution of the measurement outcome is given by
\begin{align}
\Pr(Y=y\mid x,i)
=
\operatorname{Tr}(\rho_x M_{y|i}),
\qquad \forall y\in\{0,1\}.
\end{align}

We define the sign of the correct bit as $\chi_i(x):=(-1)^{x_i}$ and the sign of the measurement outcome as $(-1)^Y$.
We also define the observable corresponding to Bob's measurement for decoding the $i$th bit as
$O_i:=M_{0|i}-M_{1|i}$ and call it the $i$th bit observable.
The POVM conditions $M_{y|i}\succeq0$ and $M_{0|i}+M_{1|i}=I$ imply that
$O_i=O_i^\dagger$ and $-I\preceq O_i\preceq I$.
Thus, $\|O_i\|_\infty\le1$ (see Appendix~\ref{app:norms} for the definition of the operator norm).
With this notation, the conditional expectation of the sign of the measurement outcome is 
\begin{align}
\mathbb E_{Y\mid x,i}[(-1)^Y]
=
\operatorname{Tr}(\rho_xO_i).
\end{align}

For a fixed pair $(x,i)$, we define Bob's decoding bias as
\begin{align}
b_{x,i}
:=
\mathbb E_{Y\mid x,i}[(-1)^{x_i+Y}]
=
\chi_i(x)\operatorname{Tr}(\rho_xO_i).
\end{align}
This is the expectation of a random variable that takes the value $+1$ when Bob's estimate is correct and $-1$ when it is incorrect.
We define the average bias over uniformly chosen input strings $x$ and bit positions $i$ as
\begin{align}
\bar b
&:=
\frac{1}{nN}\sum_{i=1}^n
\sum_{x\in\{0,1\}^n} b_{x,i}.
\label{eq:natural-qrac-score}
\end{align}
Bob's average success probability is
$p_{\mathrm{succ}} = (1+\bar b)/2$.
Thus, maximizing $\bar b$ is equivalent to maximizing the average success probability.

In what follows, we refer to a pair $\mathcal S = \bigl(\{\rho_x\}_{x\in\{0,1\}^n}, \{O_i\}_{i=1}^n\bigr)$ of encoding states and bit observables as a fixed QRAC strategy, and write $\bar b(\mathcal S)$ for its average bias.
The explicit constructions \cite{suzuki2026,kondo2026} and the matching
upper bound \cite{tan2026} give
\begin{align}
\max_{\mathcal S}\bar b(\mathcal S)
&=\beta_\star=\sqrt{1-\frac1n},
\label{eq:optimal_bias}
\end{align}
where the maximum is over all fixed $(n,n-1)$-QRAC strategies $\mathcal S$.
Our main goal is to characterize the states and measurements attaining this optimal bias for $(n,n-1)$-QRACs, and to contrast this rigidity with the $(n,n-2)$ setting ($\dim\mathcal H\le 2^{n-2}$).

\subsection{Bit Operators and Binary Helstrom Observables}
\label{subsec:bit_helstrom}

First, let
\begin{align}
\sigma_{i,y}
&:=\frac2N\sum_{x:\,x_i=y}\rho_x
\label{eq:conditional-average-state}
\end{align}
be the conditional average state received by Bob when the value of the $i$th bit is fixed to $y\in\{0,1\}$.
Decoding the $i$th bit can be viewed as a binary state discrimination problem between $\sigma_{i,0}$ and $\sigma_{i,1}$ with equal prior probabilities.
We introduce the $i$th bit operator
\begin{align}
\Delta_i
:=
\frac{1}{2}
\bigl(
\sigma_{i,0}-\sigma_{i,1}
\bigr)
=
\frac{1}{N}
\sum_{x\in\{0,1\}^n}
\chi_i(x)\rho_x.
\label{eq:delta-i-def}
\end{align}
The operator $\Delta_i$ captures how much information about the $i$th bit is encoded in the state ensemble.
Indeed, if $\Delta_i=0$, then $\sigma_{i,0}=\sigma_{i,1}$, and Bob cannot estimate $x_i$ from the received quantum state with an average success probability greater than $1/2$.

For a fixed family of encoding states, the average bias for the $i$th bit achieved by a binary observable $O$ is given by
\begin{align}
\mathcal B_i(O)
&:=
\frac{1}{N}\sum_{x\in\{0,1\}^n}
\chi_i(x)\operatorname{Tr}(\rho_x O)
=\operatorname{Tr}(\Delta_i O),
\end{align}
where we used Eq.~\eqref{eq:delta-i-def}.

The optimal binary discrimination for the $i$th bit is achieved by the Helstrom measurement \cite{helstrom1976}, whose observable and binary POVM are defined by
\begin{align}
O_i^{\mathrm H}:=\operatorname{sign}(\Delta_i),
\qquad
M_{y|i}^{\mathrm H}:=\frac{I+(-1)^yO_i^{\mathrm H}}2,
\qquad y\in\{0,1\}.
\end{align}
Here, we set $\operatorname{sign}(0)=0$, so that each measurement outcome is assigned probability $1/2$ on the zero eigenspace of $\Delta_i$.
The assignment on the zero eigenspace does not affect the optimal bias.
The spectral representation of $O_i^{\mathrm H}$ is given in Appendix~\ref{app:binary-helstrom-spectral}.
By duality between the trace norm and the operator norm (Appendix~\ref{app:norms}), we have $|\mathcal B_i(O)|\le\|\Delta_i\|_1$ for any Hermitian operator $O$ with $\|O\|_\infty\le1$.
Since $O_i^{\mathrm H}$ attains this bound, we denote the $i$th Helstrom bias by
\begin{align}
b_i^{\mathrm H}
:=\mathcal B_i(O_i^{\mathrm H})
=\|\Delta_i\|_1.
\label{eq:helstrom-bias-definition}
\end{align}

We write the average bias for the $i$th bit of a fixed QRAC strategy as
\begin{align}
b_i:=\mathcal B_i(O_i)
=\operatorname{Tr}(\Delta_iO_i).
\label{eq:bit-bias-definition}
\end{align}
Applying the above bound to $O=O_i$ gives $|b_i|\le\|\Delta_i\|_1=b_i^{\mathrm H}$.
Therefore,
\begin{align}
|\bar b|
=
\left|\frac1n\sum_{i=1}^n b_i\right|
\le
\frac1n\sum_{i=1}^n|b_i|
\le
\frac1n\sum_{i=1}^n b_i^{\mathrm H}
=:\bar b^{\mathrm H}.
\label{eq:average-helstrom-bound}
\end{align}

\subsection{Canonical Clifford QRAC}
\label{subsec:canonical_qrac}

We now construct encoding states and bit measurements attaining the optimal average bias $\beta_\star=\sqrt{1-1/n}$; we refer to this construction as the canonical Clifford QRAC. Although we describe the construction in an auxiliary space $\mathbb C^N$ of dimension $N=2^n$, the encoding states lie in a subspace $\mathcal H_{\mathrm{can}}\subset\mathbb C^N$ of dimension $d=2^{n-1}$.

\subsubsection{Clifford Generators and the Rank-Half Projector}

Let $\{|x\rangle:x=(x_1,\ldots,x_n)\in\{0,1\}^n\}$ be the computational basis of $\mathbb C^N$.
We write $X_i$ and $Z_i$ for the Pauli operators acting on the $i$th qubit and define
\begin{align}
T_i:=Z_1Z_2\cdots Z_{i-1}X_i,
\qquad i\in[n].
\end{align}
These operators correspond to the odd-indexed Majorana operators in the Jordan--Wigner representation \cite{jordanwigner1928}.
As generators of the Clifford algebra, they satisfy
\begin{align}
T_i^\dagger=T_i,
\qquad
T_iT_j+T_jT_i=2\delta_{ij}I_N.
\label{eq:clifford-relations}
\end{align}

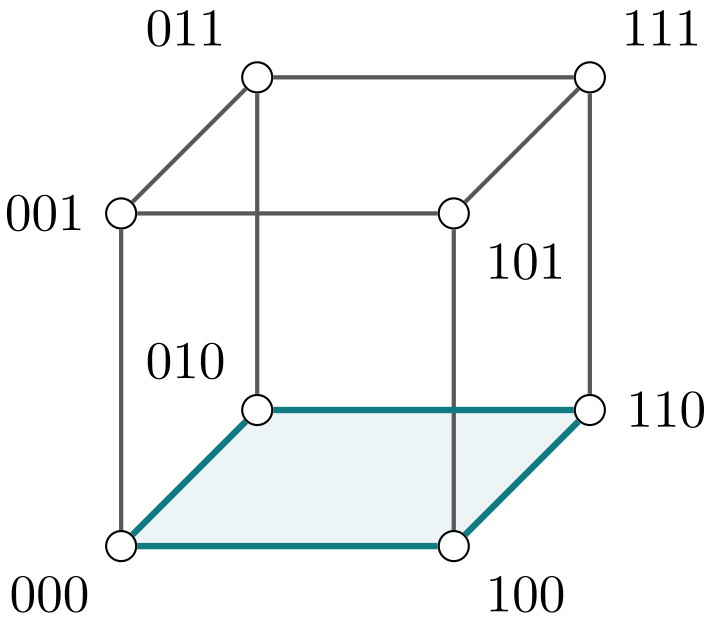
\begin{figure}[htbp]
\centering
\begin{tikzpicture}[
  font=\small,
  vertex/.style={
    circle,draw,fill=white,inner sep=2pt
  },
  edge/.style={
    draw=black!65,line width=.8pt
  },
  face/.style={
    draw=tealpath,line width=1.2pt
  }
]
\fill[tealpath,opacity=.08]
  (0,0)--(2.2,0)--(3.1,.9)--(.9,.9)--cycle;

\node[vertex,label={below left:$000$}]
  (v000) at (0,0) {};
\node[vertex,label={below right:$100$}]
  (v100) at (2.2,0) {};
\node[vertex,label={above left:$010$}]
  (v010) at (.9,.9) {};
\node[vertex,label={right:$110$}]
  (v110) at (3.1,.9) {};

\node[vertex,label={left:$001$}]
  (v001) at (0,2.2) {};
\node[vertex,label={below right:$101$}]
  (v101) at (2.2,2.2) {};
\node[vertex,label={above left:$011$}]
  (v011) at (.9,3.1) {};
\node[vertex,label={above right:$111$}]
  (v111) at (3.1,3.1) {};

\draw[edge] (v001)--(v101)--(v111)--(v011)--(v001)--cycle;

\draw[edge] (v000)--(v001);
\draw[edge] (v100)--(v101);
\draw[edge] (v010)--(v011);
\draw[edge] (v110)--(v111);

\draw[face] (v000)--(v100)--(v110)--(v010)--(v000)--cycle;
\end{tikzpicture}
\caption{
The $3$-dimensional hypercube.
Each vertex represents a bit string $x_1x_2x_3$, and each edge corresponds to flipping a single bit.
The shaded square face is obtained by fixing $x_3=0$ and varying $x_1$ and $x_2$.
}
\label{fig:hypercube-example}
\end{figure}

We first describe how $T_i$ acts on the computational basis.
Let $e_i\in\{0,1\}^n$ be the bit string with a $1$ in the $i$th position and $0$s elsewhere, and define
\begin{align}
s_i(x):=\sum_{k=1}^{i-1}x_k\pmod 2.
\end{align}
Since $X_i$ flips the $i$th bit and $Z_k$ multiplies the computational basis vector $|x\rangle$ by $(-1)^{x_k}$, we obtain
\begin{align}
T_i|x\rangle
&=(-1)^{s_i(x)}|x\oplus e_i\rangle,
\label{eq:canonical-signed-flip}
\end{align}
where $\oplus$ denotes bitwise addition modulo $2$.
Thus, $T_i$ flips the $i$th bit and applies a sign determined by the parity of the preceding bits.
If we view the computational basis vectors as vertices of the $n$-dimensional hypercube, the Clifford generator $T_i$ acts as a signed bit flip along an edge in direction $i$.
The $n$-dimensional hypercube is the graph with vertex set $\{0,1\}^n$ in which two vertices are joined by an edge if their Hamming distance is $1$.
Varying two distinct bits while fixing all other bits gives a square face with four vertices and four edges.
Figure~\ref{fig:hypercube-example} shows the case $n=3$.

We define the equally weighted sum of the Clifford generators by
\begin{align}
J
:=
\frac{1}{\sqrt n}
\sum_{i=1}^nT_i.
\label{eq:canonical-J}
\end{align}
Equation~\eqref{eq:clifford-relations} gives $J^2=I_N$, so the eigenvalues of $J$ are $\pm1$.
Since each $T_i$ has trace zero, $\operatorname{Tr}J=0$, and the two eigenspaces each have dimension $N/2$.
We define the projector onto the $+1$ eigenspace of $J$ by
\begin{align}
P_0
:=
\frac{I_N+J}{2}.
\label{eq:canonical-projector}
\end{align}
It satisfies $\operatorname{rank}P_0=N/2=d$.
We denote the $+1$ eigenspace of $J$ by
\begin{align}
\mathcal H_{\mathrm{can}}
:=
\{|\phi\rangle\in\mathbb C^N:J|\phi\rangle=|\phi\rangle\}.
\end{align}

\subsubsection{Canonical Code States}

The space $\mathcal H_{\mathrm{can}}$ defined above has dimension $d$ and is isomorphic to $\mathbb C^d$.
We define the canonical code states as density operators on this space.
For each input $x\in\{0,1\}^n$, we project the computational basis vector $|x\rangle\in\mathbb C^N$ with $P_0$ and define the normalized state vector by
\begin{align}
|\psi_x^{\mathrm{can}}\rangle
:=
\sqrt{2}\,P_0|x\rangle.
\label{eq:canonical-code-vector}
\end{align}
The corresponding pure state is
$\rho_x^{\mathrm{can}}:=|\psi_x^{\mathrm{can}}\rangle\langle\psi_x^{\mathrm{can}}|$.
Since $P_0^2=P_0$ and $\langle x|J|x\rangle=0$, we have
\begin{align}
\|\psi_x^{\mathrm{can}}\|^2
=2\langle x|P_0|x\rangle
=1.
\end{align}
Thus, $\rho_x^{\mathrm{can}}$ is a normalized pure state.

Summing over all inputs $x$ gives
\begin{align}
\sum_{x\in\{0,1\}^n}\rho_x^{\mathrm{can}}
&=
2P_0.
\label{eq:canonical-tight-frame-full}
\end{align}
Since $P_0$ acts as the identity on the $d$-dimensional code space $\mathcal H_{\mathrm{can}}$, restricting Eq.~\eqref{eq:canonical-tight-frame-full} to this space yields
\begin{align}
\sum_{x\in\{0,1\}^n}\rho_x^{\mathrm{can}}
=
2I_d.
\label{eq:canonical-tight-frame}
\end{align}
The uniform average of the code states is therefore the maximally mixed state
\begin{align}
\frac1N\sum_{x\in\{0,1\}^n}\rho_x^{\mathrm{can}}
=\frac{I_d}{d}.
\end{align}
Since each state vector has unit norm and the corresponding projectors sum to $2I_d$, the family $\{|\psi_x^{\mathrm{can}}\rangle\}_x$ forms a unit-norm tight frame with frame bound $2$.

\subsubsection{Canonical Bit Observables}
\label{subsubsec:canonical_bit_observables}

We next construct the canonical observables for decoding each bit $x_i$ from the canonical code states.
On $\mathbb C^N$, we define the diagonal operator representing the sign of the $i$th bit by
\begin{align}
D_i
:=
\sum_{x\in\{0,1\}^n}
(-1)^{x_i}|x\rangle\langle x|.
\label{eq:canonical-Di}
\end{align}
Using the Clifford anticommutation relations in Eq.~\eqref{eq:clifford-relations}, we obtain
\begin{align}
(P_0D_iP_0)^2
=
\left(1-\frac1n\right)P_0
\label{eq:PDP_square}
\end{align}
for the compression $P_0D_iP_0$ of $D_i$ to the code space.
The detailed calculation is given in Appendix~\ref{app:compressed-bit-proof}.
We define the canonical observable for the $i$th bit by
\begin{align}
O_i^{\mathrm{can}}
:=
\left.
\beta_\star^{-1}P_0D_iP_0
\right|_{\mathcal H_{\mathrm{can}}}.
\label{eq:canonical-bit-observable}
\end{align}
By Eq.~\eqref{eq:PDP_square} and $P_0|_{\mathcal H_{\mathrm{can}}}=I_d$, we have
$(O_i^{\mathrm{can}})^\dagger=O_i^{\mathrm{can}}$ and
$(O_i^{\mathrm{can}})^2=I_d$.
The corresponding binary projective measurement is given by
\begin{align}
M_{y|i}^{\mathrm{can}}
:=
\frac12
\left(
I_d+(-1)^yO_i^{\mathrm{can}}
\right),
\qquad y\in\{0,1\}.
\label{eq:canonical-bit-povm}
\end{align}

Next, we verify that this observable is the Helstrom observable for the canonical code states.
The bit operator on $\mathcal H_{\mathrm{can}}$ is
\begin{align}
\Delta_i^{\mathrm{can}}
&:=
\frac1N\sum_{x\in\{0,1\}^n}
\chi_i(x)\rho_x^{\mathrm{can}}
=
\left.
\frac2N P_0D_iP_0
\right|_{\mathcal H_{\mathrm{can}}}
=
\frac{\beta_\star}{d}O_i^{\mathrm{can}}.
\label{eq:canonical-delta}
\end{align}
Since $\beta_\star/d$ is positive,
$O_i^{\mathrm{can}}=\operatorname{sign}(\Delta_i^{\mathrm{can}})$.
Thus, $O_i^{\mathrm{can}}$ is the Helstrom observable for discriminating the value of the $i$th bit.
Since all $d$ eigenvalues of $O_i^{\mathrm{can}}$ are $\pm1$, the Helstrom bias of the canonical construction,
$b_i^{\mathrm{H,can}}:=\|\Delta_i^{\mathrm{can}}\|_1$, satisfies
\begin{align}
b_i^{\mathrm{H,can}}
&=
\frac{\beta_\star}{d}\|O_i^{\mathrm{can}}\|_1
=
\beta_\star.
\end{align}
The canonical strategy therefore attains the optimal average bias
$\bar b^{\mathrm{can}}=\beta_\star$ in Eq.~\eqref{eq:optimal_bias}.

In this construction, the same bias is attained for every input string and bit position:
\begin{align}
b_{x,i}^{\mathrm{can}}
:=
\chi_i(x)\operatorname{Tr}
\left(\rho_x^{\mathrm{can}}O_i^{\mathrm{can}}\right)
=
\beta_\star.
\label{eq:canonical-pointwise-bias}
\end{align}
The calculation of this pointwise bias is given in Appendix~\ref{app:canonical_pointwise_bias}.

\subsubsection{Canonical Gram Geometry}
\label{subsubsec:canonical_gram_geometry}

We have constructed the canonical code states and bit observables using the Clifford generators and the projector.
We now examine the geometry of the code states through their pairwise inner products.
We define the Gram matrix of the state vectors $\{|\psi_x^{\mathrm{can}}\rangle\}_{x\in\{0,1\}^n}$ by
\begin{align}
K^{\mathrm{can}}_{xy}
:=
\langle
\psi_x^{\mathrm{can}}
|
\psi_y^{\mathrm{can}}
\rangle.
\end{align}
Since
$
K^{\mathrm{can}}_{xy}
=
2\langle x|P_0|y\rangle
=
\langle x|(I_N+J)|y\rangle,
$
the Gram matrix is
\begin{align}
K^{\mathrm{can}}
=
I_N+J
=
2P_0.
\label{eq:canonical-gram-matrix}
\end{align}
Using $J=n^{-1/2}\sum_iT_i$, we can write its entries as
\begin{align}
K^{\mathrm{can}}_{xy}
&=\delta_{xy}
+\frac1{\sqrt n}
\sum_{i=1}^n\langle x|T_i|y\rangle.
\label{eq:canonical-gram-entries}
\end{align}

Let $\mathbf1_{\{C\}}$ denote the indicator function, which is $1$ if condition $C$ holds and $0$ otherwise.
We write the Hamming distance between bit strings $x$ and $y$ as
\begin{align}
d_H(x,y):=\sum_{i=1}^n\mathbf1_{\{x_i\neq y_i\}}.
\end{align}
Equation~\eqref{eq:canonical-signed-flip} gives
\begin{align}
K^{\mathrm{can}}_{xy}
=
\begin{cases}
1,
&x=y,
\\[1mm]
\dfrac{(-1)^{s_i(x)}}{\sqrt n},
&y=x\oplus e_i,
\\[3mm]
0,
&d_H(x,y)\ge2.
\end{cases}
\end{align}

\begin{figure}[htbp]
\centering
\begin{tikzpicture}[
  >=Stealth,
  font=\small,
  vertex/.style={
    circle,draw,fill=white,inner sep=1.8pt
  },
  teal/.style={
    draw=tealpath,line width=1pt,->
  },
  orange/.style={
    draw=orangepath,line width=1pt,->
  }
]
\node[vertex,label={below left:$x$}]
  (x) at (0,0) {};
\node[vertex,label={below right:$x\oplus e_i$}]
  (i) at (3.4,0) {};
\node[vertex,label={above left:$x\oplus e_j$}]
  (j) at (0,2.2) {};
\node[vertex,label={above right:$x\oplus e_i\oplus e_j$}]
  (z) at (3.4,2.2) {};

\draw[teal] (x) --
  node[below] {$\eta_i(x)$} (i);
\draw[teal] (i) --
  node[right] {$\eta_j(x\oplus e_i)$} (z);
\draw[orange] (x) --
  node[left] {$\eta_j(x)$} (j);
\draw[orange] (j) --
  node[above] {$\eta_i(x\oplus e_j)$} (z);
\end{tikzpicture}
\caption{
Two paths on a square face of the hypercube.
The product of the edge signs along the path that takes direction $i$ and then direction $j$ has the opposite sign from the product along the path that takes the two directions in reverse order.
}
\label{fig:canonical-square-paths}
\end{figure}
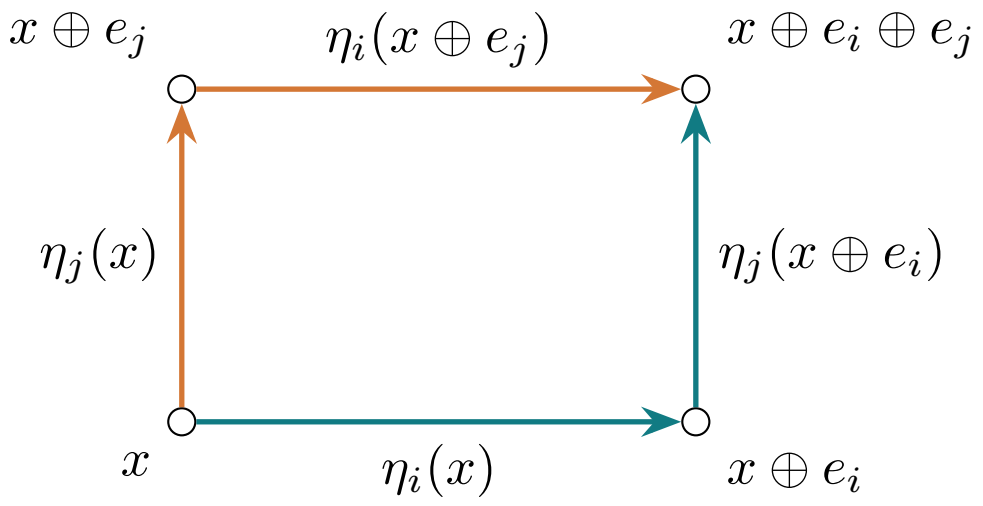

We write the sign of the inner product along the edge from $x$ to $x\oplus e_i$ as $\eta_i(x):=(-1)^{s_i(x)}$.
These signs satisfy a constraint on each square face.
Applying the Clifford anticommutation relation $T_iT_j=-T_jT_i$ for $i\ne j$ to $|x\rangle$ and using Eq.~\eqref{eq:canonical-signed-flip} gives
\begin{align}
\eta_i(x)\eta_j(x\oplus e_i)
=
-\eta_j(x)\eta_i(x\oplus e_j),
\qquad i\ne j.
\label{eq:canonical-square-cancellation}
\end{align}
As shown in Fig.~\ref{fig:canonical-square-paths}, the vertices $x$, $x\oplus e_i$, $x\oplus e_j$, and $x\oplus e_i\oplus e_j$ form a square face.
The equation above states that the sign products along the two paths between opposite vertices differ in sign.
Since each $\eta_i(x)$ is $\pm1$, we have
\begin{align*}
\eta_i(x)\eta_j(x\oplus e_i)
\eta_i(x\oplus e_j)\eta_j(x)
&=-1.
\end{align*}
Thus, the product of the inner-product signs along the four edges of each square face is $-1$.

\subsection{Equivalence of Strategies}
\label{subsec:equivalence}

In the previous subsection, we constructed the canonical Clifford QRAC in a specific coordinate representation.
When physically identifying a QRAC strategy, we must account for freedoms that do not affect its performance: the choice of Hilbert-space basis, the labeling of the input bit positions, and the assignment of the labels $0$ and $1$ for each bit.

Consider two QRAC strategies
\begin{align}
\mathcal S
=
\bigl(
\{\rho_x\}_{x\in\{0,1\}^n},
\{O_i\}_{i=1}^n
\bigr),
\qquad
\mathcal S'
=
\bigl(
\{\rho'_x\}_{x\in\{0,1\}^n},
\{O'_i\}_{i=1}^n
\bigr).
\end{align}
For a permutation $\pi\in S_n$ of the bit positions, we define its action on a bit string by
\begin{align}
[\pi(x)]_j
:=
x_{\pi^{-1}(j)},
\label{eq:bit-permutation-action}
\end{align}
which satisfies $[\pi(x)]_{\pi(i)}=x_i$.
For a bit-flip pattern $t=(t_1,\ldots,t_n)\in\{0,1\}^n$, the operation $x\mapsto x\oplus t$ exchanges the labels $0$ and $1$ for each bit $i$ with $t_i=1$.
Let $\mathcal H$ and $\mathcal H'$ be the code spaces of $\mathcal S$ and $\mathcal S'$, respectively.
We say that $\mathcal S$ and $\mathcal S'$ are equivalent if there exist a permutation $\pi$, a bit-flip pattern $t$, and a unitary or antiunitary map $\Theta:\mathcal H\to\mathcal H'$ such that
\begin{align}
\rho'_x
&=
\Theta
\rho_{\pi(x\oplus t)}
\Theta^{-1},
\label{eq:strategy-equivalence-states}\\
O'_i
&=
(-1)^{t_i}
\Theta
O_{\pi(i)}
\Theta^{-1}
\label{eq:strategy-equivalence-observables}
\end{align}
for all $x$ and $i$.
These equivalence transformations relabel the conditional readout statistics of the QRAC and preserve the average bias $\bar b$.
The calculation showing this invariance is given in Appendix~\ref{app:equivalence-score-proof}.

When the encoding states are pure, $\rho_x=|\psi_x\rangle\langle\psi_x|$, each state vector is defined only up to a phase $\theta_x\in\mathbb R$.
The transformation
\begin{align}
|\psi_x\rangle\longmapsto e^{i\theta_x}|\psi_x\rangle
\end{align}
leaves the density operator unchanged.
We call this freedom the vertex phase gauge.
With $D_\theta:=\operatorname{diag}(e^{i\theta_x})_x$, the Gram matrix with entries $K_{xy}:=\langle\psi_x|\psi_y\rangle$ transforms as
\begin{align}
K_{xy}\longmapsto e^{-i\theta_x}K_{xy}e^{i\theta_y},
\qquad
K\longmapsto D_\theta^\dagger K D_\theta.
\end{align}

We now examine how the equivalence transformations defined above act on the Gram matrix.
Bit flips and permutations of bit positions reorder the rows and columns according to the corresponding relabeling of the inputs.
The map $\Theta$, which acts on both the states and the observables, preserves inner products between state vectors if it is unitary and takes their complex conjugates if it is antiunitary.
For two equivalent pure-state strategies, let $K$ and $K'$ be their Gram matrices after matching the input labels.
Up to the choice of vertex phases, we have
\begin{align*}
K'
&=
\begin{cases}
D_\theta^\dagger K D_\theta,
&\text{if $\Theta$ is unitary},\\
D_\theta^\dagger\overline K D_\theta,
&\text{if $\Theta$ is antiunitary}.
\end{cases}
\end{align*}

\subsection{Exact Rigidity of Optimal $(n,n-1)$-QRACs}
\label{subsec:exact_theorem}

The following theorem shows that, for any fixed strategy attaining the optimal average bias, a single unitary map takes both the encoding states and the bit observables of the canonical Clifford construction to those of the given strategy, while preserving the input labels and bit positions.

\begin{theorem}[Exact rigidity]
\label{thm:exact-rigidity}

Let $n\ge2$ and consider a fixed QRAC strategy on a Hilbert space $\mathcal H$ with $\dim\mathcal H\le d:=2^{n-1}$ given by
\begin{align}
\mathcal S
=
\bigl(
\{\rho_x\}_{x\in\{0,1\}^n},
\{O_i\}_{i=1}^n
\bigr).
\end{align}
Suppose that this strategy attains the optimal average bias
\begin{align}
\bar b=\beta_\star=\sqrt{1-\frac1n}.
\end{align}

Then $\dim\mathcal H=d$, all encoding states $\rho_x$ are pure,
and their uniform average is maximally mixed:
\begin{align}
S=\frac1N\sum_x\rho_x=\frac{I_{\mathcal H}}{d}.
\end{align}
Moreover, there exists a unitary map $U:\mathcal H_{\mathrm{can}}\to\mathcal H$ such that, for all $x$ and $i$,
\begin{align}
\rho_x
&=U\rho_x^{\mathrm{can}}U^\dagger,
\label{eq:exact-rigidity-states}\\
O_i
&=UO_i^{\mathrm{can}}U^\dagger.
\label{eq:exact-rigidity-measurements}
\end{align}
In particular, this strategy is equivalent to the canonical Clifford strategy in the sense of Sec.~\ref{subsec:equivalence}.

If we write $\rho_x=|\psi_x\rangle\langle\psi_x|$, then there exist phases $\theta_x\in\mathbb R$ such that
\begin{align}
|\psi_x\rangle
=
e^{i\theta_x}U|\psi_x^{\mathrm{can}}\rangle,
\qquad \forall x.
\end{align}
For every input $x$ and bit position $i$, we also have
\begin{align}
\chi_i(x)\operatorname{Tr}(\rho_xO_i)
=
\beta_\star.
\end{align}

\end{theorem}

Theorem~\ref{thm:exact-rigidity} assumes only the dimension constraint and optimality of the single average quantity $\bar b=\beta_\star$. It does not assume uniformity of the bias across input strings and bit positions, purity of the encoding states, projectivity of the measurements, or any particular structure of the Gram matrix.

\subsection{Inequivalent Optimal Strategies with Identical Readout Statistics}

When one fewer qubit is used for encoding---that is, in the $(n,n-2)$-QRAC setting for $n\ge4$ with $\dim\mathcal H\le 2^{n-2}$---optimal strategies are no longer unique up to equivalence. The optimal average bias is $\beta_2:=\sqrt{1-2/n}$ \cite{tan2026}.

\begin{theorem}[Nonuniqueness with identical readout statistics]
\label{thm:nm2-identical-statistics}

For every $n\ge4$, there exists a continuous family of optimal fixed $(n,n-2)$-QRAC strategies that are pairwise inequivalent in the sense of Sec.~\ref{subsec:equivalence}.
Every strategy in this family satisfies
\begin{align}
\Pr(Y=y\mid x,i)
&=\frac{1+(-1)^{x_i+y}\beta_2}{2}
\label{eq:nm2-identical-readout}
\end{align}
for all $x\in\{0,1\}^n$, $i\in[n]$, and $y\in\{0,1\}$.

\end{theorem}

As a concrete example, consider a $(4,2)$-QRAC.
In the construction in Appendix~\ref{app:nonrigidity_n_minus_two}, each bit position $i$ is assigned an angle $\theta_i$, and the code states in Eq.~\eqref{eq:nm2-code-states} are defined from an angle sequence satisfying Eq.~\eqref{eq:nm2-angle-condition}.
Here, we take $\boldsymbol\theta(t)=(0,\pi/2,t,t+\pi/2)$ with $0<t<\pi/4$.
By Eq.~\eqref{eq:nm2-identical-readout}, for every $t$ in this interval, the success probability is $(1+1/\sqrt2)/2$ for every input string and bit position.

The inputs $0000$ and $1010$ differ in the first and third bits, so Eq.~\eqref{eq:nm2-distance-two-overlap} gives $\sin^2(\theta_1-\theta_3)/4=\sin^2(t)/4$ for the squared magnitude of the inner product between the corresponding state vectors.
The invariant defined from the overlaps for all pairs of bit positions in Eq.~\eqref{eq:nm2-scalar-invariant} is $F(\boldsymbol\theta(t))=(7+\cos(4t))/32$, which is strictly decreasing on this interval.
Thus, distinct values of $t$ give distinct equivalence classes even when bit relabelings are allowed.

Appendix~\ref{app:nonrigidity_n_minus_two} gives the construction of the strategies, the calculation of their readout statistics, and the proof of their pairwise inequivalence.

\section{PGM Bounds and Equality Conditions}
\label{sec:binary_pgm_square_law}

In this section, we use the PGM for decoding the entire input string to derive an upper bound on the average bias.
We first establish the binary PGM square law, $(b_i^{\mathrm H})^2\le b_i^{\mathrm{PGM}}$, where $b_i^{\mathrm{PGM}}$ is the bias obtained by decoding the $i$th bit of the PGM output, and derive its equality conditions. We then rewrite the PGM bias in terms of the average Hamming distance and combine it with the dimension constraint to obtain an optimality chain.
The equality conditions at each step of this chain are used to prove exact rigidity in the next section.

\subsection{Pretty-Good Measurement and Coarse-Grained Observables}
\label{subsec:pgm_def}

In Sec.~\ref{subsec:bit_helstrom}, we considered the optimal binary discrimination problem for each bit $i$.
Here, we introduce the pretty-good measurement (PGM) for identifying the input string $x$ from the state ensemble $\{\rho_x\}_{x\in\{0,1\}^n}$ \cite{hausladen1994,eldar2001,barnum2002}.
We use the PGM as an auxiliary measurement in the analysis, distinct from the measurements that Bob uses to decode individual bits.

Let
\begin{align}
S:=\frac1N\sum_x\rho_x
\label{eq:average-state-definition}
\end{align}
be the uniform average state of the ensemble.
We define the PGM effects for the uniform prior by
\begin{align}
M_z^{\mathrm{PGM}}
:=
\frac{1}{N}
S^{-1/2}\rho_zS^{-1/2},
\qquad z\in\{0,1\}^n.
\label{eq:full-pgm}
\end{align}
As an average of density operators, $S$ is Hermitian and positive semidefinite.
It has the spectral decomposition
$S=\sum_{\lambda_j>0}\lambda_j|j\rangle\langle j|$,
where $\lambda_j>0$ are its positive eigenvalues and $|j\rangle$ are the corresponding orthonormal eigenvectors.
For any $\alpha>0$, we define
$S^{-\alpha}:=\sum_{\lambda_j>0}\lambda_j^{-\alpha}|j\rangle\langle j|$,
so that $S^{-\alpha}$ acts as zero on the kernel of $S$.

By the definition of the average state, the PGM effects satisfy
\begin{align}
\sum_{z\in\{0,1\}^n}M_z^{\mathrm{PGM}}
&=S^{-1/2}SS^{-1/2}
=\sum_{\lambda_j>0}|j\rangle\langle j|
=:\Pi_S.
\label{eq:pgm-completeness}
\end{align}
Let $\mathcal H_S:=\operatorname{span}\{|j\rangle:\lambda_j>0\}$ be the subspace spanned by the eigenvectors of $S$ with positive eigenvalues.
Then $\Pi_S$ is the projector onto $\mathcal H_S$.
On this subspace, Eq.~\eqref{eq:pgm-completeness} gives
$\sum_{z\in\{0,1\}^n}M_z^{\mathrm{PGM}}=I_{\mathcal H_S}$.
Equation~\eqref{eq:average-state-definition} and $\rho_x\succeq0$ for all $x$ imply that
\begin{align}
\rho_x=\Pi_S\rho_x\Pi_S,
\qquad \forall x.
\label{eq:encoding-support}
\end{align}
Thus, every encoding state acts as zero on the orthogonal complement of $\mathcal H_S$.
We can therefore treat all encoding states as operators on $\mathcal H_S$, where the PGM effects form a POVM.

We call this measurement, whose outcome is an $n$-bit string, the full PGM.
For a uniformly distributed input $X\in\{0,1\}^n$, let $Z\in\{0,1\}^n$ denote the decoded string returned by this measurement.
We define the transition probabilities of the classical channel induced by the measurement by
\begin{align}
T_{xz}
&:=\Pr(Z=z\mid X=x)
=\operatorname{Tr}(\rho_xM_z^{\mathrm{PGM}}).
\label{eq:pgm-transition}
\end{align}
Since $X$ is uniformly distributed, the joint distribution is
\begin{align}
\Pr(X=x,Z=z)=\frac1N T_{xz}.
\label{eq:pgm-joint-distribution}
\end{align}
For each $x$, we have $T_{xz}\ge0$ for all $z$ and
$\sum_{z\in\{0,1\}^n}T_{xz}=1$.

Lin and de Wolf \cite{lindewolf2025} decoded individual bits from the full PGM output and bounded the Hamming distance between the decoded string and the input.
We likewise group the output strings $z$ according to the value $z_i$ of the $i$th bit.
For $y\in\{0,1\}$, we define
\begin{align}
M_{y|i}^{\mathrm{PGM}}
&:=\sum_{z:\,z_i=y}M_z^{\mathrm{PGM}}
=\frac12S^{-1/2}\sigma_{i,y}S^{-1/2}.
\label{eq:coarse-pgm-effects}
\end{align}
The last equality follows from the definition of the PGM in Eq.~\eqref{eq:full-pgm} and the definition of the conditional average states in Eq.~\eqref{eq:conditional-average-state}.
Since $S=(\sigma_{i,0}+\sigma_{i,1})/2$, these are the effects of the PGM for the two states $\sigma_{i,0}$ and $\sigma_{i,1}$ with equal prior probabilities, and they form a binary POVM on $\mathcal H_S$.
The corresponding observable
$O_i^{\mathrm{PGM}}:=M_{0|i}^{\mathrm{PGM}}-M_{1|i}^{\mathrm{PGM}}$
is the binary observable obtained by coarse-graining the full PGM according to the $i$th bit and satisfies $\|O_i^{\mathrm{PGM}}\|_\infty\le1$.
These definitions give
\begin{align}
O_i^{\mathrm{PGM}}
&=\sum_{z\in\{0,1\}^n}\chi_i(z)M_z^{\mathrm{PGM}}
=S^{-1/2}\Delta_iS^{-1/2}.
\label{eq:coarse-pgm-delta}
\end{align}
The last equality uses the definition of the bit operator in Eq.~\eqref{eq:delta-i-def}.

We define the average bias for the $i$th bit achieved by this coarse-grained PGM by
\begin{align}
b_i^{\mathrm{PGM}}
&:=\mathcal B_i(O_i^{\mathrm{PGM}})
=\operatorname{Tr}(\Delta_iO_i^{\mathrm{PGM}}).
\label{eq:pgm-bias-expectation}
\end{align}
Using Eq.~\eqref{eq:coarse-pgm-delta}, we obtain
\begin{align}
b_i^{\mathrm{PGM}}
&=
\operatorname{Tr}\!\left(
\Delta_iS^{-1/2}\Delta_iS^{-1/2}
\right)
=
\left\|
S^{-1/4}\Delta_iS^{-1/4}
\right\|_2^2
\ge0.
\label{eq:pgm-bias-hs}
\end{align}
Here, $\|\cdot\|_2$ denotes the Hilbert--Schmidt norm, defined in Appendix~\ref{app:norms}.
Using the transition matrix $T$ defined in Eq.~\eqref{eq:pgm-transition}, we can also write
\begin{align}
b_i^{\mathrm{PGM}}
&=
\frac1N\sum_{x,z}\chi_i(x)\chi_i(z)T_{xz}
=
\mathbb E_{X,Z}^{\mathrm{PGM}}
\left[\chi_i(X)\chi_i(Z)\right].
\label{eq:pgm-bias-transition}
\end{align}
Here, $\mathbb E_{X,Z}^{\mathrm{PGM}}$ denotes the expectation with respect to the joint distribution in Eq.~\eqref{eq:pgm-joint-distribution}.
\subsection{The Square Law and Its Equality Conditions}
\label{subsec:square_law_inequality}

The Helstrom bias and the PGM bias satisfy the following binary PGM square law, which corresponds to the binary case of Renes's performance bound for the PGM \cite{renes2017}.
In this subsection, we verify the inequality in our notation and then state the equality conditions used to classify optimal strategies.

\begin{theorem}[Binary PGM square law]
\label{thm:binary-pgm-square-law}

For every state ensemble $\{\rho_x\}_{x\in\{0,1\}^n}$ and every bit position $i\in[n]$, we have
\begin{align}
(b_i^{\mathrm H})^2
\le b_i^{\mathrm{PGM}}.
\label{eq:binary-pgm-square-law}
\end{align}

\end{theorem}

We outline the proof.
On $\mathcal H_S$, let
$A_i:=S^{1/4}O_i^{\mathrm H}S^{1/4}$ and
$B_i:=S^{-1/4}\Delta_iS^{-1/4}$.
By cyclicity of the trace,
\begin{align*}
\operatorname{Tr}(A_iB_i)
&=\operatorname{Tr}(O_i^{\mathrm H}\Delta_i)
=b_i^{\mathrm H}.
\end{align*}
Equation~\eqref{eq:pgm-bias-hs} also gives
\begin{align*}
\|B_i\|_2^2&=b_i^{\mathrm{PGM}}.
\end{align*}
Furthermore, the squared Hilbert--Schmidt norm of $A_i$ satisfies
\begin{align}
\|A_i\|_2^2
&=\operatorname{Tr}\!\left(
O_i^{\mathrm H}S^{1/2}O_i^{\mathrm H}S^{1/2}
\right)
\le\operatorname{Tr}\!\left((O_i^{\mathrm H})^2S\right)
\le\operatorname{Tr}S=1.
\end{align}
Applying the Cauchy--Schwarz inequality for the Hilbert--Schmidt inner product gives
\begin{align}
(b_i^{\mathrm H})^2
\le
\|A_i\|_2^2\|B_i\|_2^2
\le b_i^{\mathrm{PGM}}.
\end{align}
The details are given in Appendix~\ref{app:pgm-square-law-proof}.

We next state the equality conditions for the binary PGM square law.
If $b_i^{\mathrm H}=0$, then $\Delta_i=0$ and hence $b_i^{\mathrm{PGM}}=0$, so equality holds automatically.
In this case, $O_i^{\mathrm H}=0$ on $\mathcal H_S$.
We therefore assume $b_i^{\mathrm H}>0$ below.

\begin{proposition}[Equality conditions for the binary PGM square law]
\label{prop:binary-pgm-equality}
Suppose that $b_i^{\mathrm H}>0$.
Then $b_i^{\mathrm{PGM}}=(b_i^{\mathrm H})^2$ holds if and only if
\begin{align}
O_i^{\mathrm{PGM}}
=
b_i^{\mathrm H}O_i^{\mathrm H}
\label{eq:equality-summary-pgm}
\end{align}
on $\mathcal H_S$.
In this case, on $\mathcal H_S$ we also have
\begin{align}
[O_i^{\mathrm H},S]
&=0,
\label{eq:equality-summary-commute}\\
(O_i^{\mathrm H})^2
&=I_{\mathcal H_S},
\label{eq:equality-summary-reflection}\\
\Delta_i
&=b_i^{\mathrm H}SO_i^{\mathrm H}
=b_i^{\mathrm H}O_i^{\mathrm H}S.
\label{eq:delta-equality-commuting}
\end{align}

\end{proposition}

Appendix~\ref{app:pgm-equality-proof} shows how equality in the binary PGM square law implies Eqs.~\eqref{eq:equality-summary-pgm}, \eqref{eq:equality-summary-commute}, and \eqref{eq:equality-summary-reflection}.
Conversely, if Eq.~\eqref{eq:equality-summary-pgm} holds, then
\begin{align}
b_i^{\mathrm{PGM}}
&=\operatorname{Tr}(\Delta_iO_i^{\mathrm{PGM}})
=b_i^{\mathrm H}\operatorname{Tr}(\Delta_iO_i^{\mathrm H})
=(b_i^{\mathrm H})^2.
\end{align}
Substituting $O_i^{\mathrm{PGM}}=S^{-1/2}\Delta_iS^{-1/2}$ into Eq.~\eqref{eq:equality-summary-pgm} gives
$\Delta_i=b_i^{\mathrm H}S^{1/2}O_i^{\mathrm H}S^{1/2}$ on $\mathcal H_S$.
Combining this identity with $[O_i^{\mathrm H},S]=0$ yields Eq.~\eqref{eq:delta-equality-commuting}.

\subsection{From Bit Bias to Mean PGM Hamming Distance}
\label{subsec:pgm_hamming_distortion}

We express the mean Hamming distance between the input string and the decoded string in terms of the PGM bit biases.
This relates the decoding performance for individual bits to the probability of identifying the entire string.

The joint distribution of the input $X$ and the PGM output $Z$ is given by Eq.~\eqref{eq:pgm-joint-distribution}.
Let $Z_i$ denote the $i$th bit of the decoded string $Z$.
The PGM bias for the $i$th bit is the difference between the probabilities of decoding that bit correctly and incorrectly.
Indeed, Eq.~\eqref{eq:pgm-bias-transition} gives
\begin{align}
b_i^{\mathrm{PGM}}
=
\Pr(X_i=Z_i)
-
\Pr(X_i\neq Z_i)
=
1-2\Pr(X_i\neq Z_i).
\end{align}
Thus, the error probability for the $i$th bit is
\begin{align}
\Pr(X_i\neq Z_i)
=
\frac{1-b_i^{\mathrm{PGM}}}{2}.
\end{align}
The Hamming distance
$H:=d_H(X,Z)=\sum_{i=1}^n\mathbf 1_{\{X_i\neq Z_i\}}$
counts the total number of incorrectly decoded bits.
Therefore,
\begin{align}
\mathbb E_{X,Z}^{\mathrm{PGM}}[H]
&=\sum_{i=1}^n\Pr(X_i\neq Z_i)
=\frac n2\left(
1-\frac1n\sum_{i=1}^n b_i^{\mathrm{PGM}}
\right).
\label{eq:hamming-from-pgm-bias}
\end{align}
Using the joint distribution $\Pr(X=x,Z=z)=T_{xz}/N$, we can also write
\begin{align}
\mathbb E_{X,Z}^{\mathrm{PGM}}[H]
=
\frac1N\sum_{x,z}d_H(x,z)T_{xz}.
\end{align}

Let $p_{\mathrm{id}}$ denote the probability that the PGM correctly identifies the entire input string:
\begin{align}
p_{\mathrm{id}}
:=
\Pr(X=Z)
=
\frac1N\sum_x T_{xx}
=
\frac1N\sum_x
\operatorname{Tr}(\rho_xM_x^{\mathrm{PGM}}).
\label{eq:pgm-identification-probability}
\end{align}
Since $H$ is a nonnegative integer and $H\ge1$ whenever $X\neq Z$, we have
$H\ge\mathbf 1_{\{X\neq Z\}}$.
Taking expectations gives
\begin{align}
\mathbb E_{X,Z}^{\mathrm{PGM}}[H]
\ge
1-p_{\mathrm{id}}.
\label{eq:hamming-vs-identification}
\end{align}
Similarly, from
$H\ge\mathbf 1_{\{X\neq Z\}}+\mathbf 1_{\{H\ge2\}}$,
we obtain
\begin{align}
\mathbb E_{X,Z}^{\mathrm{PGM}}[H]
\ge
1-p_{\mathrm{id}}
+
\Pr(H\ge2).
\label{eq:hamming-vs-identification-gap}
\end{align}
Thus, if equality holds in Eq.~\eqref{eq:hamming-vs-identification}, the PGM can output only the input string itself or a string that differs from it in exactly one bit.

\subsection{The Dimension Bound and the Optimality Chain}
\label{subsec:dimension_bound_optimality_chain}

Tan and Jafar \cite{tan2026} proved an upper bound on the optimal average success probability of an $(n,n-1)$-QRAC by combining a bound on the Hamming distance of the string decoded by the full PGM with a dimension bound on the probability of identifying the entire string.
In this subsection, we derive a chain of inequalities with the same structure using our bias notation.
We state each inequality explicitly so that its equality conditions can be tracked in the proof of exact rigidity in the next section.

We use the dimension constraint $\dim\mathcal H\le d$ to give a lower bound on $\mathbb E_{X,Z}^{\mathrm{PGM}}[H]$.
Since $0\preceq\rho_x\preceq I$ and the PGM satisfies Eq.~\eqref{eq:pgm-completeness}, we have

\begin{align}
p_{\mathrm{id}}
=
\frac1N\sum_x\operatorname{Tr}(\rho_xM_x^{\mathrm{PGM}})
\le
\frac1N\sum_x\operatorname{Tr}(M_x^{\mathrm{PGM}})
=
\frac{\operatorname{Tr}\Pi_S}{N}.
\end{align}
It follows that
\begin{align}
p_{\mathrm{id}}
\le\frac{\operatorname{rank}S}{N}
\le\frac{\dim\mathcal H}{N}
\le\frac dN.
\label{eq:pgm-identification-rank-bound}
\end{align}
In the $(n,n-1)$ setting, this gives $p_{\mathrm{id}}\le 1/2$.
Combining this bound with Eqs.~\eqref{eq:hamming-from-pgm-bias} and \eqref{eq:hamming-vs-identification} yields
\begin{align}
\frac1n
\sum_{i=1}^n
b_i^{\mathrm{PGM}}
\le
1-\frac1n=
\beta_\star^2.
\label{eq:average-pgm-beta-bound}
\end{align}

Squaring the Helstrom bound on the average bias in Eq.~\eqref{eq:average-helstrom-bound} and applying the Cauchy--Schwarz inequality, the binary PGM square law in Eq.~\eqref{eq:binary-pgm-square-law}, and Eq.~\eqref{eq:average-pgm-beta-bound}, in that order, gives the following chain (see Appendix~\ref{app:qrac-optimality-chain-derivation} for details).

\begin{align}
\bar b^2
\le
\left(
\frac1n
\sum_{i=1}^n
b_i^{\mathrm H}
\right)^2
\le
\frac1n
\sum_{i=1}^n
(b_i^{\mathrm H})^2
\le
\frac1n
\sum_{i=1}^n
b_i^{\mathrm{PGM}}
\le
\beta_\star^2.
\label{eq:full-optimality-chain}
\end{align}
In particular, $|\bar b|\le\beta_\star$ for every fixed strategy.
The canonical Clifford construction in Sec.~\ref{subsec:canonical_qrac} attains $\bar b=\beta_\star$.

This chain of inequalities is the starting point for the proof of exact rigidity in the next section.
If $\bar b=\beta_\star$, then the two ends of Eq.~\eqref{eq:full-optimality-chain} are equal, so equality holds at every step.
In particular, Eq.~\eqref{eq:hamming-from-pgm-bias} gives $\mathbb E_{X,Z}^{\mathrm{PGM}}[H]=1/2$, and equality also holds at every step of the following chain:
\begin{align}
\mathbb E_{X,Z}^{\mathrm{PGM}}[H]
\ge
1-p_{\mathrm{id}}
\ge
1-\frac{\operatorname{rank}S}{N}
\ge
1-\frac dN
=
\frac12.
\label{eq:exact-hamming-chain}
\end{align}
We examine the consequences of these equality conditions in Sec.~\ref{subsec:exact_chain}.
We then use the operator equality conditions for the binary PGM square law to identify the states and measurements of the optimal strategy with those of the canonical Clifford construction.

\begin{corollary}[PGM locality and parity bias near optimality]
\label{cor:near-optimal-locality}

Consider a fixed $(n,n-1)$-QRAC strategy satisfying the dimension constraint $\dim\mathcal H\le 2^{n-1}$.
For a uniform input $X$ and the full PGM output $Z$, let $H:=d_H(X,Z)$.
Let $\sigma_{\mathrm{even}}$ and $\sigma_{\mathrm{odd}}$ be the average states conditioned on the parity of all $n$ input bits being even and odd, respectively.
Then
\begin{align}
\Pr(H\ge2)
&\le\frac n2(\beta_\star^2-\bar b^2),
\label{eq:near-optimal-pgm-tail}\\
\frac12\|\sigma_{\mathrm{even}}-\sigma_{\mathrm{odd}}\|_1
&\le\sqrt{n(\beta_\star^2-\bar b^2)}.
\label{eq:near-optimal-parity-bias}
\end{align}
\end{corollary}

\begin{proof}
Equation~\eqref{eq:hamming-from-pgm-bias} and the optimality chain in Eq.~\eqref{eq:full-optimality-chain} give $\mathbb E_{X,Z}^{\mathrm{PGM}}[H]\le n(1-\bar b^2)/2$.
Since $\Pr(H=0)=p_{\mathrm{id}}\le1/2$, we have
\begin{align*}
\Pr(H\ge2)
&\le\mathbb E_{X,Z}^{\mathrm{PGM}}[H]-\Pr(H\ge1)\le\frac n2(1-\bar b^2)-\frac12
=\frac n2(\beta_\star^2-\bar b^2).
\end{align*}

For a uniform input, even and odd parity each have prior probability $1/2$.
Applying the same calculation as in Eq.~\eqref{eq:coarse-pgm-effects}, with the output strings grouped by parity in place of the value of the $i$th bit, gives the binary PGM for $\sigma_{\mathrm{even}}$ and $\sigma_{\mathrm{odd}}$.
The input $X$ and output $Z$ have the same parity if and only if the number $H$ of bit positions in which they differ is even.
Using $\Pr(H=0)=p_{\mathrm{id}}\le 1/2$, we obtain the following bound on the bias for guessing the parity with this binary PGM.
\begin{align*}
b_{\mathrm{par}}^{\mathrm{PGM}}
&=2\Pr(H\text{ is even})-1\\
&=2p_{\mathrm{id}}+2\Pr(H\ge2,\ H\text{ is even})-1\\
&\le 2\Pr(H\ge2).
\end{align*}

The optimal bias for discriminating these two states is
$b_{\mathrm{par}}^{\mathrm H}=\|\sigma_{\mathrm{even}}-\sigma_{\mathrm{odd}}\|_1/2$.
Applying the same binary PGM square-law argument (Theorem~\ref{thm:binary-pgm-square-law}) to the equiprobable pair $\{\sigma_{\mathrm{even}}, \sigma_{\mathrm{odd}}\}$ gives $(b_{\mathrm{par}}^{\mathrm H})^2\le b_{\mathrm{par}}^{\mathrm{PGM}}$.
Equation~\eqref{eq:near-optimal-parity-bias} then follows from Eq.~\eqref{eq:near-optimal-pgm-tail}.

\end{proof}

Figure~\ref{fig-r21-equality-saturation} shows the optimality chain for a general fixed QRAC strategy.
Figure~\ref{fig-r21-equality-propagation} shows how the equality conditions at the optimal value lead to exact rigidity.

\clearpage
\begin{landscape}
\begingroup

\noindent
\begin{adjustbox}{
  max width=\linewidth,
  max totalheight=.94\vsize,
  center
}
\begin{minipage}{\linewidth}
\centering

\begin{adjustbox}{max width=\linewidth}
\begin{tikzpicture}[
  x=1cm,
  y=1cm,
  r21arrow/.style={
    -{Stealth[length=2.8mm]},
    draw=r21ink,
    line width=1pt
  }
]

\node[
  font=\bfseries\fontsize{17}{19}\selectfont,
  anchor=south
] at (12,.3) {General fixed QRAC strategy};


\RBox{r21orange}{b0}{(.25,0)}{6.90cm}
{Inputs (Sec.~\ref{subsec:task_score})}{%
  \(
  \begin{aligned}
    x
      &\in\{0,1\}^n,\\
    \chi_i(x)
      &=(-1)^{x_i}
  \end{aligned}
  \)\\[4pt]
  Inputs and bit positions are sampled\\
  independently and uniformly.
}

\RBox{r21orange}{b1}{(8.25,0)}{6.90cm}
{Encoding space (Secs.~\ref{subsec:task_score}, \ref{subsec:pgm_def})}{
  \(
  \begin{aligned}
    \rho_x
      &\in\mathcal D(\mathcal H),\\
    S
      &=\frac1N\sum_x\rho_x,\\
  \operatorname{rank}S
    &\le\dim\mathcal H\le d=2^{n-1}
  \end{aligned}
  \)
}

\RBox{r21orange}{b2}{(16.25,0)}{6.90cm}
{Bit operators and\\
 Helstrom observables
 (Sec.~\ref{subsec:bit_helstrom})}{
  \(
  \begin{aligned}
    \Delta_i
      &=\frac1N\sum_x\chi_i(x)\rho_x,\\
    b_i
      &=\operatorname{Tr}(\Delta_iO_i),\\
    \bar b
      &=\frac1n\sum_i b_i,\\
    O_i^{\mathrm H}
      &=\operatorname{sign}(\Delta_i),\\
    b_i^{\mathrm H}
      &=\|\Delta_i\|_1,\\
    |b_i|
      &\le b_i^{\mathrm H}
  \end{aligned}
  \)
}

\node[fit=(b0)(b1)(b2),inner sep=0pt] (row1) {};


\RBox{r21orange}{b3}
{($ (row1.south -| .25,0) + (0,-.65) $)}
{10.85cm}
{Full PGM and coarse graining
  (Sec.~\ref{subsec:pgm_def})}{
  \(
  \begin{aligned}
    M_z^{\mathrm{PGM}}
      &=\frac1N S^{-1/2}\rho_zS^{-1/2},\\
    O_i^{\mathrm{PGM}}
      &=S^{-1/2}\Delta_iS^{-1/2},\\
    b_i^{\mathrm{PGM}}
      &=\operatorname{Tr}(\Delta_iO_i^{\mathrm{PGM}}),\\
    T_{xz}
      &=\operatorname{Tr}(\rho_xM_z^{\mathrm{PGM}}),\\
    p_{\mathrm{id}}
      &=\frac1N\sum_x T_{xx}
  \end{aligned}
  \)\\[5pt]
}

\RBox{r21orange}{b4}
{($ (row1.south -| 12.15,0) + (0,-.65) $)}
{11.00cm}
{Bounds
  (Secs.~\ref{subsec:square_law_inequality}--
  \ref{subsec:dimension_bound_optimality_chain})}{
  \(
  \begin{aligned}
    (b_i^{\mathrm H})^2
      &\le b_i^{\mathrm{PGM}},\end{aligned}\)\\[5pt]
      \(\begin{aligned}
       \mathbb E_{X,Z}^{\mathrm{PGM}}[d_H(X,Z)]
      =\frac n2
        \left(1-\frac1n\sum_i b_i^{\mathrm{PGM}}\right)\ge 1-p_{\mathrm{id}},\end{aligned}\)\\[5pt]
      \(\begin{aligned}
    p_{\mathrm{id}}
      &\le\frac{\operatorname{rank}S}{N}
       \le\frac{\dim\mathcal H}{N}
       \le\frac dN
       =\frac12
  \end{aligned}
  \)
}

\node[fit=(b3)(b4),inner sep=0pt] (row2) {};

\RBox{r21orange}{b5}
{($ (row2.south -| .25,0) + (0,-.65) $)}
{22.90cm}
{Optimality chain
  (Sec.~\ref{subsec:dimension_bound_optimality_chain})}{
  \(
  \begin{aligned}
    \bar b^2
      &\le
        \left(\frac1n\sum_i b_i^{\mathrm H}\right)^2
       \le
        \frac1n\sum_i(b_i^{\mathrm H})^2
       \le
        \frac1n\sum_i b_i^{\mathrm{PGM}}
       \le\beta_\star^2,\\
    \beta_\star
      &:=\sqrt{1-\frac1n}
  \end{aligned}
  \)
}


\draw[r21arrow]
  (b0.east)--(b1.west);
\draw[r21arrow]
  (b1.east)--(b2.west);

\draw[r21arrow]
  (b1.south)--++(0,-.30)-|(b3.north);
\draw[r21arrow]
  (b2.south)--++(0,-.30)-|(b4.north);
\draw[r21arrow]
  (b2.south)
  -- ++(0,-.18)
  -| node[pos=.25,above,font=\scriptsize]
     {
     }
  (b3.north);

\draw[r21arrow]
  (b3.east)--(b4.west);

\draw[r21arrow]
  (b4.south)--++(0,-.30)-|(b5.north);

\end{tikzpicture}
\end{adjustbox}

\par\medskip
\captionsetup{font=small}

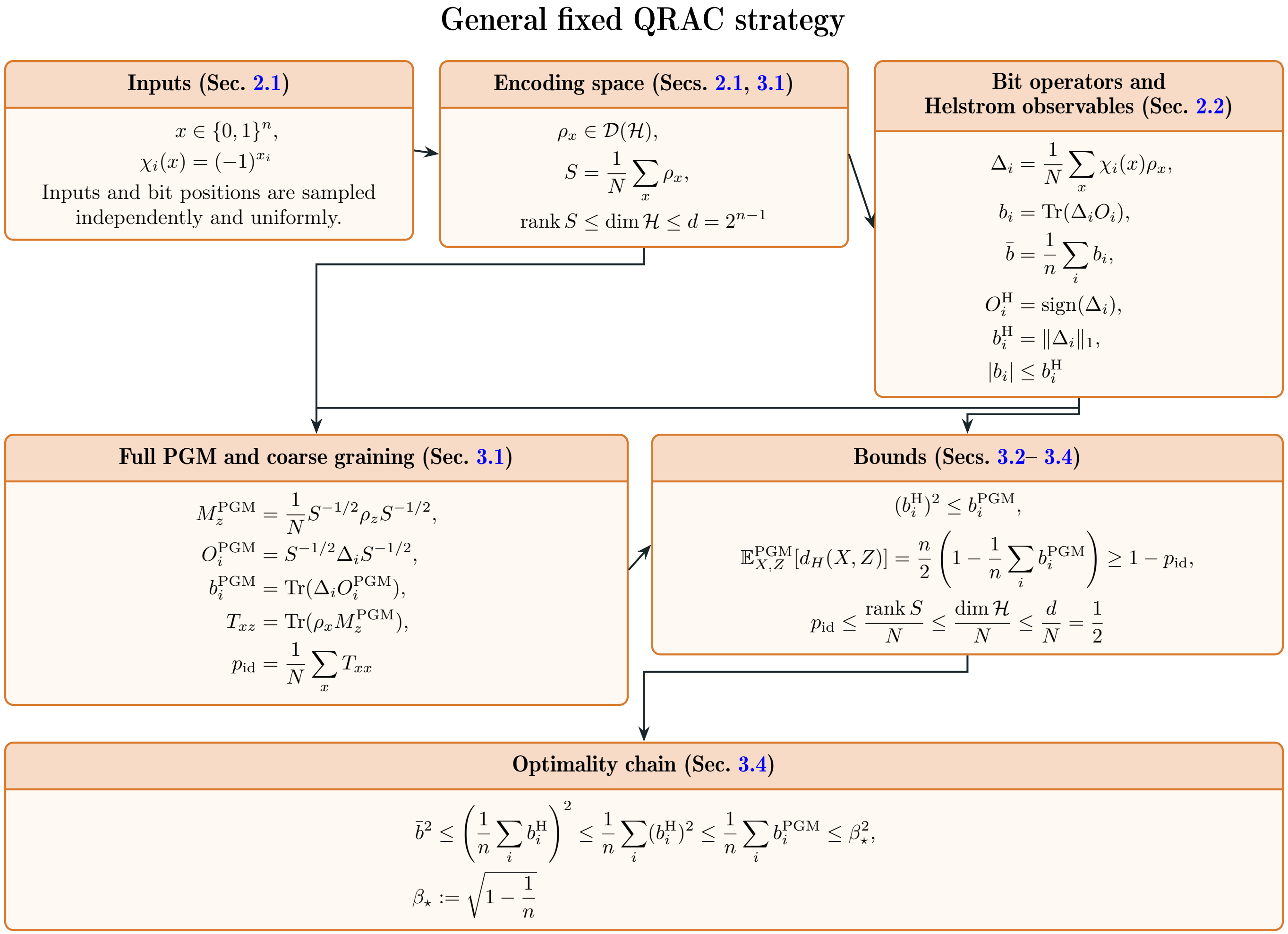
\captionof{figure}[Optimality chain for a fixed QRAC strategy]{
Relations among the inputs, encoding, bit observables, PGM, and optimality chain for a general fixed QRAC strategy.
Optimality of the average bias is not assumed at this stage.
}
\label{fig-r21-equality-saturation}

\end{minipage}
\end{adjustbox}
\par

\endgroup
\end{landscape}
\clearpage
\begingroup

\renewcommand{\RBox}[6]{
  \node[
    rectangle split,
    rectangle split parts=2,
    rectangle split part fill={#1head,#1pale},
    draw=#1,
    line width=.8pt,
    rounded corners=1mm,
    anchor=north west,
    align=center,
    text width=#4,
    inner xsep=2.5mm,
    inner ysep=2mm,
    font=\fontsize{9.5}{11.5}\selectfont
  ] (#2) at #3
  {
    {\bfseries\fontsize{10}{12}\selectfont #5}
    \nodepart{two}#6
  };
}

\noindent
\begin{adjustbox}{
  max width=\linewidth,
  max totalheight=.94\textheight,
  center
}
\begin{minipage}{\linewidth}
\centering

\begin{adjustbox}{max width=\linewidth}
\begin{tikzpicture}[
  x=1cm,
  y=1cm,
  r21arrow/.style={
    -{Stealth[length=2.2mm]},
    draw=r21ink,
    line width=.8pt
  },
  r21line/.style={
    draw=r21ink,
    line width=.8pt
  }
]

\node[
  font=\bfseries\fontsize{13}{15}\selectfont,
  anchor=south,
  align=center
] at (7.55,.3)
{Consequences of optimality
  (\(\bar b=\beta_\star\))};


\RBox{r21teal}{b0}{(.2,0)}{14.20cm}
{Equality saturation
  (Secs.~\ref{subsubsec:exact_chain_saturation}--
  \ref{subsubsec:exact_dimension_hamming})}{
  \(
  \begin{aligned}
    \bar b^2
      &=
      \left(\frac1n\sum_i b_i^{\mathrm H}\right)^2
      =
      \frac1n\sum_i(b_i^{\mathrm H})^2
      =
      \frac1n\sum_i b_i^{\mathrm{PGM}}
      =
      \beta_\star^2,\\[2pt]
    \mathbb E_{X,Z}^{\mathrm{PGM}}
      [d_H(X,Z)]
      &=1-p_{\mathrm{id}}=\frac12,\\[2pt]
    p_{\mathrm{id}}
      &=\frac{\operatorname{rank}S}{N}
       =\frac{\dim\mathcal H}{N}
       =\frac dN
       =\frac12
  \end{aligned}
  \)
}

\node[fit=(b0),inner sep=0pt] (row1) {};


\RBox{r21teal}{b1}
{($ (row1.south -| .2,0) + (0,-.65) $)}
{4.00cm}
{Bit equalities\\
  (Sec.~\ref{subsubsec:exact_chain_saturation})}{
  \(
  \begin{aligned}
    b_i
      &=b_i^{\mathrm H}=\beta_\star,\\
    b_i^{\mathrm{PGM}}
      &=\beta_\star^2
  \end{aligned}
  \)
}

\RBox{r21teal}{b2}
{($ (row1.south -| 5.2,0) + (0,-.65) $)}
{4.00cm}
{Full-dimensional support\\
  (Sec.~\ref{subsubsec:exact_dimension_hamming})}{
  \(
  \begin{aligned}
    \operatorname{rank}S
      &=\dim\mathcal H=d
  \end{aligned}
  \)
}

\RBox{r21teal}{b3}
{($ (row1.south -| 10.2,0) + (0,-.65) $)}
{4.00cm}
{PGM locality\\
  (Sec.~\ref{subsubsec:exact_dimension_hamming})}{
  \(
  \begin{aligned}
    T_{xz}
      &=0\ \  \text{if }d_H(x,z)\ge2
  \end{aligned}
  \)
}

\node[fit=(b1)(b2)(b3),inner sep=0pt] (row2) {};


\RBox{r21teal}{b4}
{($ (row2.south -| .2,0) + (0,-1.05) $)}
{6.50cm}
{Operator identities\\
  (Sec.~\ref{subsubsec:exact_operator_identities})}{
  \(
  \begin{aligned}
    O_i^{\mathrm{PGM}}
      &=\beta_\star O_i^{\mathrm H},\\
    [O_i^{\mathrm H},S]
      &=0,\\
    \Delta_i
      &=\beta_\star SO_i^{\mathrm H},\\
    \operatorname{rank}\Delta_i
      &=d,\\
    O_i
      &=O_i^{\mathrm H}
  \end{aligned}
  \)
}

\RBox{r21teal}{b5}
{($ (row2.south -| 7.7,0) + (0,-1.05) $)}
{6.50cm}
{Pure tight frame\\
  (Sec.~\ref{subsec:exact_tight_frame})}{
  \(
  \begin{aligned}
    \rho_x
      &=|\psi_x\rangle\langle\psi_x|,\\
    S
      &=\frac1d I_d
  \end{aligned}
  \)\\[4pt]
  The even- and odd-parity state families\\
  are orthonormal bases.
}

\node[fit=(b4)(b5),inner sep=0pt] (row3) {};


\RBox{r21teal}{b6}
{($ (row3.south -| .2,0) + (0,-.80) $)}
{14.20cm}
{Gram geometry
  (Secs.~\ref{subsec:exact_tight_frame}--%
  \ref{subsec:signed_hypercube})}{%
  After fixing vertex phases:\\[3pt]
  \(
  \begin{aligned}
  \langle\widetilde\psi_x|\widetilde\psi_y\rangle
       =
       \begin{cases}
         1, & x=y,\\
         \eta_i(x)/\sqrt n, & y=x\oplus e_i,\\
         0, & d_H(x,y)\ge2,
       \end{cases}\\[3pt]
    \eta_i(x)
      &\in\{+1,-1\},\\
    \eta_i(x)\eta_j(x\oplus e_i)
    \eta_i(x\oplus e_j)\eta_j(x)
      &=-1
      \quad(i\neq j)
  \end{aligned}
  \)
}

\node[fit=(b6),inner sep=0pt] (row4) {};


\RBox{r21teal}{b7}
{($ (row4.south -| .2,0) + (0,-.85) $)}
{14.20cm}
{Canonical states and measurements
  (Sec.~\ref{subsec:exact_gram})}{%
  \(
  \begin{aligned}
    \rho_x
      &=U\rho_x^{\mathrm{can}}U^\dagger,\\
    O_i
      &=UO_i^{\mathrm{can}}U^\dagger
  \end{aligned}
  \)\\[4pt]
  A common unitary
  \(U:\mathcal H_{\mathrm{can}}\to\mathcal H\).
}


\draw[r21arrow]
  (b0.south)--++(0,-.28)-|(b1.north);

\draw[r21arrow]
  (b0.south)--++(0,-.28)-|(b2.north);

\draw[r21arrow]
  (b0.south)--++(0,-.28)-|(b3.north);


\coordinate (joinOp) at
  ($ (row2.south -| b4.north) + (0,-.50) $);

\draw[r21line]
  (b1.south)--(joinOp);

\draw[r21line]
  (b2.south west)--(joinOp);

\draw[r21arrow]
  (joinOp)--(b4.north);


\coordinate (joinFrame) at
  ($ (row2.south -| b5.north) + (0,-.50) $);

\draw[r21line]
  (b2.south east)--(joinFrame);

\draw[r21line]
  (b3.south)--(joinFrame);

\coordinate (purityRoute) at
  ($ (b0.east) + (.45,0) $);

\draw[r21line]
  (b0.east)
  --(purityRoute)
  --(purityRoute |- joinFrame)
  --(joinFrame);

\draw[r21arrow]
  (joinFrame)--(b5.north);


\coordinate (joinGram) at
  ($ (row3.south -| b6.north) + (0,-.40) $);

\draw[r21line]
  (b4.south)--++(0,-.20)-|(joinGram);

\draw[r21line]
  (b5.south)--++(0,-.20)-|(joinGram);

\draw[r21arrow]
  (joinGram)--(b6.north);


\coordinate (joinFinal) at
  ($ (row4.south -| b7.north) + (0,-.42) $);

\draw[r21line]
  (b6.south)--(joinFinal);

\coordinate (operatorRoute) at
  ($ (b4.west) + (-.45,0) $);

\draw[r21line]
  (b4.west)
  --(operatorRoute)
  --(operatorRoute |- joinFinal)
  --(joinFinal);

\draw[r21arrow]
  (joinFinal)--(b7.north);

\end{tikzpicture}
\end{adjustbox}

\par\medskip
\captionsetup{font=small}

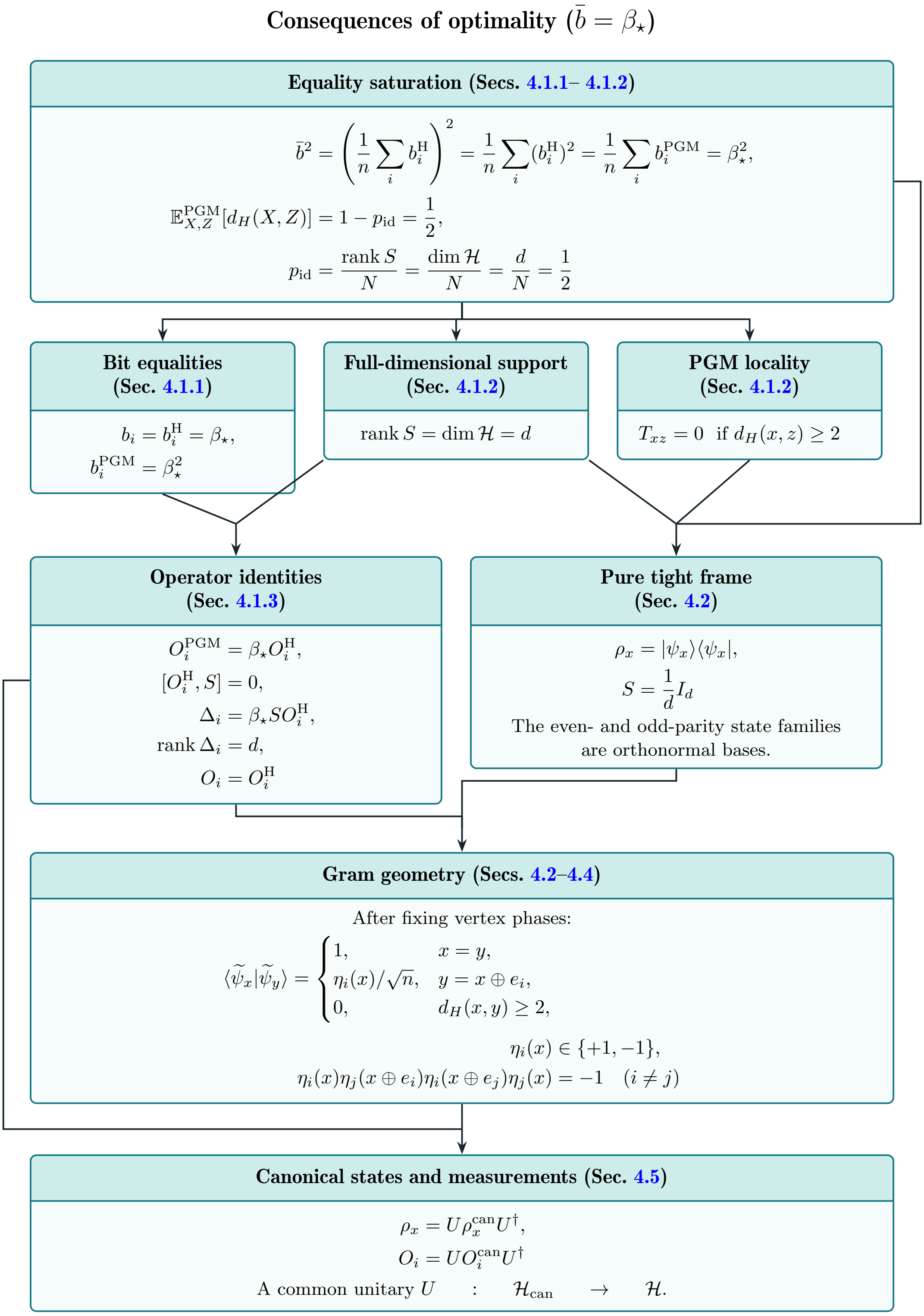
\captionof{figure}[Proof outline for exact rigidity]{
Outline of the proof from optimality to exact rigidity.
Converging lines indicate that multiple conditions are used together, and each step retains the conclusions of the preceding steps.
The path on the right uses saturation of the dimension bound on the identification probability to establish purity.
The path on the left uses the operator identities to identify the measurements.
}
\label{fig-r21-equality-propagation}

\end{minipage}
\end{adjustbox}
\par

\endgroup
\clearpage

\section{Exact Rigidity of Optimal $(n,n-1)$-QRACs}
\label{sec:exact_rigidity}

In the previous section, we derived the known upper bound of Tan and Jafar \cite{tan2026} in our notation.
Throughout this section, we consider a fixed $(n,n-1)$-QRAC strategy with $\dim\mathcal H\le d=2^{n-1}$ and assume that
\begin{align}
\bar b=\beta_\star.
\label{eq:exact-assumption}
\end{align}
The performance assumption is optimality of the average bias alone.
We make no assumption that the bias is uniform across input strings and bit positions.

\paragraph{Remark.}
When $\bar b=\beta_\star$, Eq.~\eqref{eq:near-optimal-parity-bias} implies $\sigma_{\mathrm{even}}=\sigma_{\mathrm{odd}}$.
Thus, every optimal strategy hides the parity of the entire input, and the classification of Essayag and Zabokritskiy \cite{essayag2026b} applies.
The dimension constraint $\dim\mathcal H\le 2^{n-1}$ forces the ancillary state to have rank one, so their classification also yields our rigidity theorem.
The proof below is self-contained and does not rely on that classification.
The main difference in deriving the upper bound on the average bias is how the lower bound $\mathbb E_{X,Z}^{\mathrm{PGM}}[H]\ge 1/2$ is obtained.
Our proof derives it from a dimension-dependent upper bound on $p_{\mathrm{id}}$.
Essayag and Zabokritskiy derive it from the assumption that the parity of the entire input is hidden \cite{essayag2026b}. 

\subsection{The Optimality Chain and Equality Propagation}
\label{subsec:exact_chain}

In this subsection, we examine the equality conditions in the optimality chain \eqref{eq:full-optimality-chain}.
We then use the equality conditions for the binary PGM square law (Proposition~\ref{prop:binary-pgm-equality}) to determine the relation between the bit operators and Bob's bit observables.

\begin{corollary}[Consequences of optimality]
\label{cor:optimality-consequences}

Let $n\ge2$ and suppose that a fixed QRAC strategy with $\dim\mathcal H\le d=2^{n-1}$ attains $\bar b=\beta_\star$.
Then the following statements hold.
\begin{enumerate}
\item
For each bit $i$, we have
\begin{align}
b_i=b_i^{\mathrm H}=\beta_\star,
\qquad
b_i^{\mathrm{PGM}}=\beta_\star^2.
\end{align}

\item
The average state and the PGM probability of identifying the entire string satisfy
\begin{align}
\operatorname{rank}S=\dim\mathcal H=d,
\qquad
p_{\mathrm{id}}=\frac12.
\end{align}
The transition probabilities also satisfy
\begin{align}
T_{xz}=0
\qquad \text{if } d_H(x,z)\ge2.
\end{align}

\item
For each bit $i$, the following identities hold on $\mathcal H$:
\begin{align}
\begin{aligned}
O_i^{\mathrm{PGM}}
  &=\beta_\star O_i^{\mathrm H},\\
[O_i^{\mathrm H},S]
  &=0,\\
\Delta_i
  &=\beta_\star SO_i^{\mathrm H}
   =\beta_\star O_i^{\mathrm H}S,\\
(O_i^{\mathrm H})^2
  &=I_{\mathcal H},\\
\operatorname{rank}\Delta_i
  &=d,\\
O_i
  &=O_i^{\mathrm H}
   =\operatorname{sign}(\Delta_i).
\end{aligned}
\end{align}
\end{enumerate}

\end{corollary}
We prove these statements in order.

\subsubsection{Saturation of the Optimality Chain}
\label{subsubsec:exact_chain_saturation}

Consider the optimality chain \eqref{eq:full-optimality-chain} derived in the previous section.
By Eq.~\eqref{eq:exact-assumption}, both ends of the chain are equal to $\beta_\star^2$, so equality holds at every step.
Since $\bar b=\beta_\star>0$ and $b_i^{\mathrm H}\ge0$, we obtain
\begin{align}
\bar b
=
\frac1n\sum_{i=1}^n b_i^{\mathrm H}
&=
\beta_\star,
\label{eq:exact-helstrom-average}\\
\frac1n\sum_{i=1}^n
(b_i^{\mathrm H})^2
&=
\beta_\star^2,
\label{eq:exact-helstrom-second-moment}\\
\frac1n\sum_{i=1}^n
b_i^{\mathrm{PGM}}
&=
\beta_\star^2.
\label{eq:exact-pgm-average}
\end{align}

First, by optimality of the Helstrom measurement, $b_i^{\mathrm H}-b_i\ge0$ for each $i$.
Equation~\eqref{eq:exact-helstrom-average} gives $\frac1n\sum_{i=1}^n(b_i^{\mathrm H}-b_i)=0$.
It follows that
\begin{align}
b_i=b_i^{\mathrm H},
\qquad \forall i\in[n].
\label{eq:exact-helstrom-saturation}
\end{align}
Thus, each bit measurement used by Bob attains the Helstrom bias for the given state ensemble.
Next, Eqs.~\eqref{eq:exact-helstrom-average} and \eqref{eq:exact-helstrom-second-moment} give
\begin{align}
0
&=
\frac1n\sum_{i=1}^n
(b_i^{\mathrm H})^2
-
\left(
\frac1n\sum_{i=1}^n b_i^{\mathrm H}
\right)^2
=
\frac1n\sum_{i=1}^n
(b_i^{\mathrm H}-\beta_\star)^2.
\end{align}
Each summand is nonnegative, so $b_i^{\mathrm H}=\beta_\star$ for every $i$.
Thus, the Helstrom bias is the same for all bits.
Furthermore, the binary PGM square law \eqref{eq:binary-pgm-square-law} gives
$b_i^{\mathrm{PGM}}-(b_i^{\mathrm H})^2\ge0$ for every $i$.
Equations~\eqref{eq:exact-helstrom-second-moment} and \eqref{eq:exact-pgm-average} give
$(1/n)\sum_{i=1}^n[b_i^{\mathrm{PGM}}-(b_i^{\mathrm H})^2]=0$.
Therefore,
\begin{align}
b_i^{\mathrm{PGM}}
=
(b_i^{\mathrm H})^2
=
\beta_\star^2,
\qquad \forall i\in[n].
\label{eq:exact-square-law-saturation}
\end{align}

Combining these equalities yields
\begin{align}
b_i=b_i^{\mathrm H}=\beta_\star,
\qquad
b_i^{\mathrm{PGM}}=\beta_\star^2,
\qquad \forall i\in[n].
\label{eq:exact-local-biases}
\end{align}
Thus, optimality of the average bias alone implies that Bob's measurements attain the Helstrom biases, that the Helstrom biases are uniform across bits, and that the binary PGM square law is saturated for every bit.

\subsubsection{Saturation of the Dimension and Hamming Bounds}
\label{subsubsec:exact_dimension_hamming}

We next examine how equality in the bound on the average PGM bias constrains the transition probabilities.
Substituting Eq.~\eqref{eq:exact-pgm-average} into Eq.~\eqref{eq:hamming-from-pgm-bias} gives
\begin{align}
\mathbb E_{X,Z}^{\mathrm{PGM}}[H]
&=
\frac n2(1-\beta_\star^2)
=
\frac12.
\label{eq:exact-hamming-expectation}
\end{align}
Since the mean Hamming distance at the left end of the chain \eqref{eq:exact-hamming-chain} is also $1/2$, equality holds at every step.
It follows that
\begin{align}
p_{\mathrm{id}}=\frac12,
\qquad
\operatorname{rank}S=d.
\label{eq:exact-dimension-saturation}
\end{align}
Combining this with the dimension constraint $\dim\mathcal H\le d$ gives
\begin{align}
\dim\mathcal H
=
\operatorname{rank}S
=
d.
\label{eq:dimH_rankS_d}
\end{align}
Thus, in an optimal strategy, the average state $S$ has full rank on the encoding space $\mathcal H$.

We now examine equality in the lower bound \eqref{eq:hamming-vs-identification} on the mean Hamming distance.
Under the optimality assumption, using the transition probabilities $T_{xz}$ defined in Eq.~\eqref{eq:pgm-transition}, we obtain
\begin{align}
0&=\mathbb E_{X,Z}^{\mathrm{PGM}}[H]
-
(1-p_{\mathrm{id}})
\\
&=
\frac1N\sum_{x,z}
\left[
d_H(x,z)-\mathbf 1_{\{x\neq z\}}
\right]T_{xz}
\\
&=
\frac1N
\sum_{\substack{x,z\\d_H(x,z)\ge2}}
(d_H(x,z)-1)T_{xz}.
\end{align}
Therefore,
\begin{align}
T_{xz}=0,
\qquad
\text{if }d_H(x,z)\ge2.
\label{eq:exact-transition-locality}
\end{align}
Thus, for each input $x$, the full PGM can output only $x$ itself or a string at Hamming distance $1$ from $x$.

\subsubsection{Consequences of the Binary PGM Equality Conditions
}
\label{subsubsec:exact_operator_identities}

By Eq.~\eqref{eq:exact-square-law-saturation}, we have
$b_i^{\mathrm{PGM}}=(b_i^{\mathrm H})^2=\beta_\star^2$ for each bit $i$.
Since $b_i^{\mathrm H}=\beta_\star>0$, Proposition~\ref{prop:binary-pgm-equality} applies.
By Eq.~\eqref{eq:dimH_rankS_d}, $S$ is positive definite on $\mathcal H$.
Therefore, Eqs.~\eqref{eq:equality-summary-pgm}, \eqref{eq:equality-summary-commute}, and \eqref{eq:equality-summary-reflection} hold on the entire encoding space $\mathcal H$, giving
\begin{align}
O_i^{\mathrm{PGM}}
&=\beta_\star O_i^{\mathrm H},
\label{eq:exact-pgm-helstrom-relation}\\
[O_i^{\mathrm H},S]
&=0,
\label{eq:exact-helstrom-commutation}\\
(O_i^{\mathrm H})^2
&=I_{\mathcal H}.
\label{eq:exact-helstrom-reflection}
\end{align}
Substituting $b_i^{\mathrm H}=\beta_\star$ into Eq.~\eqref{eq:delta-equality-commuting} also gives
\begin{align}
\Delta_i
=\beta_\star SO_i^{\mathrm H}
=\beta_\star O_i^{\mathrm H}S.
\label{eq:exact-bit-factorization}
\end{align}
Here, $S$ is positive definite, and $(O_i^{\mathrm H})^2=I_{\mathcal H}$ implies that $O_i^{\mathrm H}$ is invertible.
Together with $\beta_\star>0$, these facts yield
\begin{align}
\operatorname{rank}\Delta_i=\dim\mathcal H,
\qquad \forall i\in[n].
\label{eq:exact-bit-full-support}
\end{align}
Substituting the definitions \eqref{eq:helstrom-bias-definition} and \eqref{eq:bit-bias-definition} into Eq.~\eqref{eq:exact-helstrom-saturation} shows that Bob's bit observable $O_i$ satisfies
$\operatorname{Tr}(\Delta_iO_i)=\|\Delta_i\|_1$.
By Eq.~\eqref{eq:exact-bit-full-support}, $\Delta_i$ is invertible.
Therefore, Eq.~\eqref{eq:app-unique-helstrom-observable} in the appendix gives
\begin{align}
O_i
=
O_i^{\mathrm H}
=
\operatorname{sign}(\Delta_i),
\qquad \forall i\in[n].
\label{eq:exact-actual-helstrom}
\end{align}
Thus, in an optimal strategy, Bob's bit measurements are uniquely determined by the state ensemble.

\subsection{Purity and Tight-Frame Structure}
\label{subsec:exact_tight_frame}

In this subsection, we use the equality conditions obtained in the previous subsection to show that all encoding states are pure and that their state vectors form a tight frame.
In particular, we derive from the structure of the encoding states that the average state must be the maximally mixed state $S= I_d/d$.

\subsubsection{Purity from Saturation of the Dimension Bound}

Using equality in the dimension bound \eqref{eq:exact-dimension-saturation}, the PGM completeness relation \eqref{eq:pgm-completeness}, and the definition of the identification probability \eqref{eq:pgm-identification-probability}, we obtain
\begin{align}
0
&=
\operatorname{rank}S-Np_{\mathrm{id}}\\
&=\sum_x
\operatorname{Tr}\!\left[
M_x^{\mathrm{PGM}}
\right]-\sum_x
\operatorname{Tr}\!\left[
\rho_x M_x^{\mathrm{PGM}}
\right]\\
&=
\sum_x
\operatorname{Tr}\!\left[
(I-\rho_x)M_x^{\mathrm{PGM}}
\right].
\end{align}
Since each $\rho_x$ is a density operator, $I-\rho_x\succeq0$.
Together with $M_x^{\mathrm{PGM}}\succeq0$, this gives
\begin{align}
\operatorname{Tr}\!\left[
(I-\rho_x)M_x^{\mathrm{PGM}}
\right]
=
\left\|
(I-\rho_x)^{1/2}
(M_x^{\mathrm{PGM}})^{1/2}
\right\|_2^2
\ge0.
\end{align}
Thus, $(I-\rho_x)^{1/2}(M_x^{\mathrm{PGM}})^{1/2}=0$ for every $x$, which implies
\begin{align}
(I-\rho_x)M_x^{\mathrm{PGM}}=0.
\label{eq:purity-support-condition}
\end{align}
By Eq.~\eqref{eq:dimH_rankS_d}, $S^{-1/2}$ is invertible.
Since $\rho_x\neq0$, the definition of the PGM in Eq.~\eqref{eq:full-pgm} implies that $M_x^{\mathrm{PGM}}\neq0$.
We can therefore choose a unit vector $|\phi_x\rangle$ such that $M_x^{\mathrm{PGM}}|\phi_x\rangle\neq0$.
Normalizing this vector gives
\begin{align}
|\psi_x\rangle
:=
\frac{M_x^{\mathrm{PGM}}|\phi_x\rangle}
{\|M_x^{\mathrm{PGM}}|\phi_x\rangle\|}.
\end{align}
Equation~\eqref{eq:purity-support-condition} gives
\begin{align}
(I-\rho_x)|\psi_x\rangle
=
\frac{(I-\rho_x)M_x^{\mathrm{PGM}}|\phi_x\rangle}
{\|M_x^{\mathrm{PGM}}|\phi_x\rangle\|}
=0.
\end{align}
Thus, $\rho_x|\psi_x\rangle=|\psi_x\rangle$.
Since $\rho_x$ is positive semidefinite and has trace one, it follows that
\begin{align}
\rho_x=|\psi_x\rangle\langle\psi_x|,
\qquad
\langle\psi_x|\psi_x\rangle=1,
\qquad \forall x.
\label{eq:exact-purity-result}
\end{align}
Hence, all encoding states of an optimal $(n,n-1)$-QRAC are pure.

\subsubsection{PGM Structure and Long-Range Orthogonality}

Equation~\eqref{eq:purity-support-condition} gives $M_x^{\mathrm{PGM}}=\rho_xM_x^{\mathrm{PGM}}$, and taking the adjoint yields $M_x^{\mathrm{PGM}}=M_x^{\mathrm{PGM}}\rho_x$.
Using $\rho_x=|\psi_x\rangle\langle\psi_x|$, we obtain
\begin{align}
M_x^{\mathrm{PGM}}
&=\rho_xM_x^{\mathrm{PGM}}\rho_x
=\langle\psi_x|M_x^{\mathrm{PGM}}|\psi_x\rangle
  |\psi_x\rangle\langle\psi_x|
=:q_x\rho_x.
\end{align}
Since $M_x^{\mathrm{PGM}}$ is a nonzero positive semidefinite operator, $q_x=\operatorname{Tr}M_x^{\mathrm{PGM}}>0$.
The PGM transition probabilities are therefore
\begin{align}
T_{xz}
&=\langle\psi_x|M_z^{\mathrm{PGM}}|\psi_x\rangle
=q_z|\langle\psi_x|\psi_z\rangle|^2.
\end{align}
The locality condition \eqref{eq:exact-transition-locality} and $q_z>0$ imply that state vectors corresponding to input strings at Hamming distance at least $2$ are orthogonal:
\begin{align}
\langle\psi_x|\psi_y\rangle=0
\qquad\text{if }d_H(x,y)\ge2.
\label{eq:exact-long-range-orthogonality}
\end{align}

\subsubsection{Parity Bases and Tight-Frame Structure}
\label{subsubsec:parity_bases}

We partition the vertices of the $n$-dimensional hypercube according to the parity of their bit strings.
We define the even-parity set $\mathcal E$ and the odd-parity set $\mathcal O$ by
\begin{align}
\mathcal E
&:=
\left\{
x\in\{0,1\}^n:
\sum_{i=1}^n x_i=0\pmod2
\right\},\\
\mathcal O
&:=
\left\{
x\in\{0,1\}^n:
\sum_{i=1}^n x_i=1\pmod2
\right\}.
\end{align}
The two sets have equal size, with $|\mathcal E|=|\mathcal O|=2^{n-1}=d$.
Any two distinct vertices in the same parity set have Hamming distance at least $2$.
By Eq.~\eqref{eq:exact-long-range-orthogonality} and $|\mathcal E|=|\mathcal O|=d=\dim\mathcal H$, the families $\{|\psi_x\rangle:x\in\mathcal E\}$ and $\{|\psi_x\rangle:x\in\mathcal O\}$ each form an orthonormal basis of $\mathcal H$.
Hence,
\begin{align}
\sum_{x\in\mathcal E}
|\psi_x\rangle\langle\psi_x|
&=
I_d,
\label{eq:even-basis-completeness}\\
\sum_{x\in\mathcal O}
|\psi_x\rangle\langle\psi_x|
&=
I_d.
\label{eq:odd-basis-completeness}
\end{align}
Thus, the state vectors of an optimal strategy form two orthonormal bases corresponding to the even- and odd-parity parts of the hypercube.

Adding Eqs.~\eqref{eq:even-basis-completeness} and \eqref{eq:odd-basis-completeness} gives
\begin{align}
\sum_{x\in\{0,1\}^n}
|\psi_x\rangle\langle\psi_x|
&=
\sum_{x\in\mathcal E}
|\psi_x\rangle\langle\psi_x|
+
\sum_{x\in\mathcal O}
|\psi_x\rangle\langle\psi_x|
=
2I_d.
\label{eq:exact-tight-frame-identity}
\end{align}
This means that $\{|\psi_x\rangle\}_{x\in\{0,1\}^n}$ forms a unit-norm tight frame with frame bound $2$.
By the definition of the average state in Eq.~\eqref{eq:average-state-definition}, we have
\begin{align}
S
&=
\frac1N\sum_x\rho_x
=
\frac1N\sum_x|\psi_x\rangle\langle\psi_x|
=
\frac1d I_d.
\label{eq:exact-maximally-mixed-average}
\end{align}
Thus, the average state of an optimal strategy is the maximally mixed state on $\mathcal H$.

This also determines the PGM effects explicitly.
Using $S^{-1/2}=\sqrt d\,I_d$ and the definition of the PGM in Eq.~\eqref{eq:full-pgm}, we obtain
\begin{align}
M_x^{\mathrm{PGM}}
=\frac dN\rho_x
=\frac12\rho_x,
\qquad \forall x.
\label{eq:exact-uniform-pgm-weights}
\end{align}
Consequently, the coefficient introduced above is $q_x=1/2$ for every $x$.
The PGM transition probabilities are given by
\begin{align}
T_{xz}
&=\operatorname{Tr}(\rho_xM_z^{\mathrm{PGM}})
=\frac12|\langle\psi_x|\psi_z\rangle|^2.
\label{eq:exact-uniform-transition}
\end{align}
By normalization of the state vectors, the probability of correctly identifying each input string is
\begin{align}
T_{xx}&=\frac12,
\qquad \forall x.
\label{eq:exact-uniform-diagonal}
\end{align}

\subsubsection{Consequences for the Gram Matrix}
\label{subsubsec:Gram_matrix}

Finally, we express the tight-frame structure in terms of the Gram matrix.
Let $\Psi$ be the $d\times N$ matrix whose columns are the state vectors:
\begin{align}
\Psi
:=
\begin{pmatrix}
|\psi_{0\cdots0}\rangle &
\cdots &
|\psi_{1\cdots1}\rangle
\end{pmatrix}.
\end{align}
Equation~\eqref{eq:exact-tight-frame-identity} gives
\begin{align}
\Psi\Psi^\dagger=2I_d.
\label{eq:exact-frame-operator}
\end{align}
We define the corresponding Gram matrix by
\begin{align}
K:=\Psi^\dagger\Psi,
\qquad
K_{xy}=\langle\psi_x|\psi_y\rangle.
\label{eq:exact-gram-definition}
\end{align}
It follows that
\begin{align}
K^2=2K.
\label{eq:exact-gram-square}
\end{align}

By normalization of the state vectors and Eq.~\eqref{eq:exact-long-range-orthogonality}, the entries of the Gram matrix are
\begin{align}
K_{xy}
=
\begin{cases}
1,&x=y,\\
\langle\psi_x|\psi_y\rangle,
&d_H(x,y)=1,\\
0,&d_H(x,y)\ge2.
\end{cases}
\end{align}
Thus, the off-diagonal entries of the Gram matrix are supported only on the edges of the hypercube.
The magnitudes and phases of the inner products along these edges remain to be determined.

To prepare for determining the nearest-neighbor overlap magnitudes in the next subsection, we compute $\Delta_i^2$.
Substituting $S=I_d/d$ into Eq.~\eqref{eq:exact-bit-factorization} and using $(O_i^{\mathrm H})^2=I_d$ gives
\begin{align}
\Delta_i
&=\frac{\beta_\star}{d}
  O_i^{\mathrm H},
\label{eq:exact-delta}\\
\Delta_i^2
&=\frac{\beta_\star^2}{d^2}
  (O_i^{\mathrm H})^2
=\frac{\beta_\star^2}{d^2}I_d.
\label{eq:exact-delta-square}
\end{align}

\subsection{Uniform Magnitude of Nearest-Neighbor Overlaps}
\label{subsec:exact_edges}

Recall from Sec.~\ref{subsubsec:parity_bases} that $\mathcal E$ and $\mathcal O$ denote the sets of even- and odd-parity inputs, respectively. Each of the two corresponding families of state
vectors forms an orthonormal basis of $\mathcal H$.
On these two bases, we define operators that assign a sign to each basis vector according to the value of its $i$th bit:
\begin{align*}
E_i&:=\sum_{x\in \mathcal E}\chi_i(x)\rho_x,
\\
F_i&:=\sum_{x\in \mathcal O}\chi_i(x)\rho_x.
\end{align*}
Then $E_i^2=F_i^2=I_d$, and the definition of the bit operator in Eq.~\eqref{eq:delta-i-def} gives $E_i+F_i=N\Delta_i$.

Fix an even-parity input $x$.
Since $E_i|\psi_x\rangle=\chi_i(x)|\psi_x\rangle$, Eq.~\eqref{eq:exact-delta-square} and $N=2d$ give
\begin{align*}
4\beta_\star^2=\langle\psi_x|(N\Delta_i)^2|\psi_x\rangle=\langle\psi_x|(E_i+F_i)^2|\psi_x\rangle=2+2\chi_i(x)\langle\psi_x|F_i|\psi_x\rangle.
\end{align*}
We evaluate the expectation value on the right-hand side in the odd-parity basis.
By long-range orthogonality \eqref{eq:exact-long-range-orthogonality}, the only odd-parity basis vectors that can have nonzero overlap with $|\psi_x\rangle$ are those corresponding to neighbors of $x$.
Among these neighbors, only $x\oplus e_i$ differs from $x$ in the $i$th bit.
Completeness of the odd-parity basis also gives $\sum_{y\in \mathcal O}|\langle\psi_x|\psi_y\rangle|^2=1$.
Therefore,
\begin{align*}
\chi_i(x)\langle\psi_x|F_i|\psi_x\rangle
&=\sum_{y\in \mathcal O}\chi_i(x)\chi_i(y)
  |\langle\psi_x|\psi_y\rangle|^2=1-2|\langle\psi_x|\psi_{x\oplus e_i}\rangle|^2.
\end{align*}
Combining the two expressions yields $|\langle\psi_x|\psi_{x\oplus e_i}\rangle|^2 = 1-\beta_\star^2 = 1/n$ for every $x\in\mathcal E$ and $i\in[n]$. Since every edge has an even-parity endpoint and the overlap magnitude is symmetric in the two endpoints, we obtain
\begin{align}
|\langle\psi_x|\psi_{x\oplus e_i}\rangle|
&=\frac1{\sqrt n},
\qquad \forall x\in\{0,1\}^n,\ i\in[n].
\label{eq:exact-uniform-edge-overlap}
\end{align}

\subsection{Square-Face Relations and Phase Alignment
}
\label{subsec:exact_square_flux}
\label{subsec:signed_hypercube}

Let $A:=K-I_N$. Since the Gram matrix is Hermitian and $K^2=2K$ by Eq.~\eqref{eq:exact-gram-square}, we have $A=A^\dagger$ and $A^2=I_N$.
Since $K_{xx}=1$ and long-range orthogonality holds by Eq.~\eqref{eq:exact-long-range-orthogonality}, the nonzero entries of $A$ occur only on the edges of the hypercube.
We use the off-diagonal entries of $A^2=I_N$ to derive the relation satisfied by the phases of the nearest-neighbor overlaps on each square face.

Fix two distinct directions $i\neq j$ and a vertex $x$, and let $z:=x\oplus e_i\oplus e_j$.
Since $A^2=I_N$ and $x$ and $z$ are at Hamming distance $2$, we have $(A^2)_{xz}=0$.
Only vertices adjacent to both $x$ and $z$ can contribute to $(A^2)_{xz}=\sum_y A_{xy}A_{yz}$.
The only such vertices are $x\oplus e_i$ and $x\oplus e_j$.
Therefore,
\begin{align}
A_{x,x\oplus e_i}
A_{x\oplus e_i,z}
+
A_{x,x\oplus e_j}
A_{x\oplus e_j,z}
=
0.
\label{eq:exact-square-cancellation}
\end{align}
Thus, the products of the edge entries along the two length-$2$ paths between opposite vertices of a square face cancel exactly.

To express this relation in terms of phases alone, we define the phase of the directed edge from $x$ to $x\oplus e_i$ by
\begin{align}
a_i(x)
:=
\sqrt n\,A_{x,x\oplus e_i}
=
\sqrt n\,\langle\psi_x|\psi_{x\oplus e_i}\rangle.
\end{align}
By Eq.~\eqref{eq:exact-uniform-edge-overlap}, $|a_i(x)|=1$.
Since $A$ is Hermitian, we also have
\begin{align}
a_i(x\oplus e_i)=a_i(x)^*.
\label{eq:exact-edge-phase-reversal}
\end{align}
In other words, reversing the direction of an edge takes the complex conjugate of its phase.
Multiplying Eq.~\eqref{eq:exact-square-cancellation} by $n$ gives
\begin{align}
a_i(x)a_j(x\oplus e_i)
=
-a_j(x)a_i(x\oplus e_j),
\qquad i\neq j.
\label{eq:exact-square-phase-relation}
\end{align}
Since each edge phase has unit magnitude, the arguments of the phase products along the two paths differ by $\pi$ modulo $2\pi$.
These are the same two paths as in Fig.~\ref{fig:canonical-square-paths}, with the general edge phases $a_i$ in place of the canonical signs $\eta_i$.

The edge signs $\eta_i(x)$ of the canonical construction satisfy the same relation by Eq.~\eqref{eq:canonical-square-cancellation}.
We therefore define the relative edge phase by
\begin{align}
r_i(x)&:=\frac{a_i(x)}{\eta_i(x)}.
\label{eq:exact-relative-edge-phase}
\end{align}
Comparing their square-face relations gives
\begin{align}
r_i(x)r_j(x\oplus e_i)
=
r_j(x)r_i(x\oplus e_j),\qquad i\neq j.
\label{eq:exact-relative-square-consistency}
\end{align}
Thus, the products of the relative edge phases along the two paths between opposite vertices of a square face are equal.

In general, each $a_i(x)$ is a complex phase.
We use Eq.~\eqref{eq:exact-relative-square-consistency} to choose a phase factor for each state vector $|\psi_x\rangle$ so that all nearest-neighbor overlaps match those of the canonical construction.
First, $|a_i(x)|=|\eta_i(x)|=1$ gives $|r_i(x)|=1$.
Since $\eta_i(x\oplus e_i)=\eta_i(x)$, Eq.~\eqref{eq:exact-edge-phase-reversal} yields
\begin{align}
r_i(x\oplus e_i)=r_i(x)^*.
\label{eq:exact-relative-phase-reversal}
\end{align}
Thus, the product of the relative phases when traversing the same edge in both directions is
\begin{align}
r_i(x)r_i(x\oplus e_i)=1.
\label{eq:round-trip}
\end{align}

Next, let $o:=0^n$ be the reference vertex and set $u_o:=1$.
For a vertex $x$, choose an edge path from $o$ to $x$ of the form
\begin{align}
o=x^{(0)},x^{(1)},\ldots,x^{(m)}=x,
\qquad
x^{(k)}=x^{(k-1)}\oplus e_{i_k}.
\end{align}
We define $u_x$ as the product of the relative phases along this path:
\begin{align}
u_x
:=
\prod_{k=1}^{m}
r_{i_k}\bigl(x^{(k-1)}\bigr).
\label{eq:exact-vertex-phase-construction}
\end{align}

\begin{figure}[htbp]
\centering
\resizebox{.96\linewidth}{!}{%
\begin{tikzpicture}[>=Stealth,vert/.style={circle,draw,fill=white,inner sep=2.5pt},
  teal/.style={draw=tealpath,very thick,->},
  orange/.style={draw=orangepath,very thick,->}]
\node[font=\bfseries] at (2.5,5) {(A) Swap two neighboring directions};
\node[vert,label={left:$v$}] (v) at (0,1.1) {};
\node[vert,label={above:$v\oplus e_i$}] (i) at (2,3.6) {};
\node[vert,label={below:$v\oplus e_j$}] (j) at (2,-1.4) {};
\node[vert,label={right:$v\oplus e_i\oplus e_j$}] (z) at (5,1.1) {};
\draw[teal] (v) -- node[above left] {$r_i(v)$} (i);
\draw[teal] (i) -- node[above right] {$r_j(v\oplus e_i)$} (z);
\draw[orange] (v) -- node[below left] {$r_j(v)$} (j);
\draw[orange] (j) -- node[below right] {$r_i(v\oplus e_j)$} (z);
\node at (2.5,-2.7) {$r_i(v)r_j(v\oplus e_i)=r_j(v)r_i(v\oplus e_j)$};
\begin{scope}[xshift=10cm]
\node[font=\bfseries] at (2,5) {(B) Remove a backtrack};
\node[vert,label={below:$v$}] (a) at (0,1.1) {};
\node[vert,label={below:$v\oplus e_i$}] (b) at (4,1.1) {};
\draw[teal] (a) to[bend left=32] node[above] {$r_i(v)$} (b);
\draw[orange] (b) to[bend left=32] node[below] {$r_i(v\oplus e_i)=r_i(v)^*$} (a);
\node at (2,-2.7) {$r_i(v)r_i(v\oplus e_i)=1$};
\end{scope}
\end{tikzpicture}
}
\caption[Two operations establishing path independence]{
Two basic operations that establish path independence.
(A) Swapping two consecutive steps in distinct directions preserves the phase product.
(B) The phase product for traversing an edge and returning along it is $1$.
}
\label{fig-r21-relative-path-independence}
\end{figure}
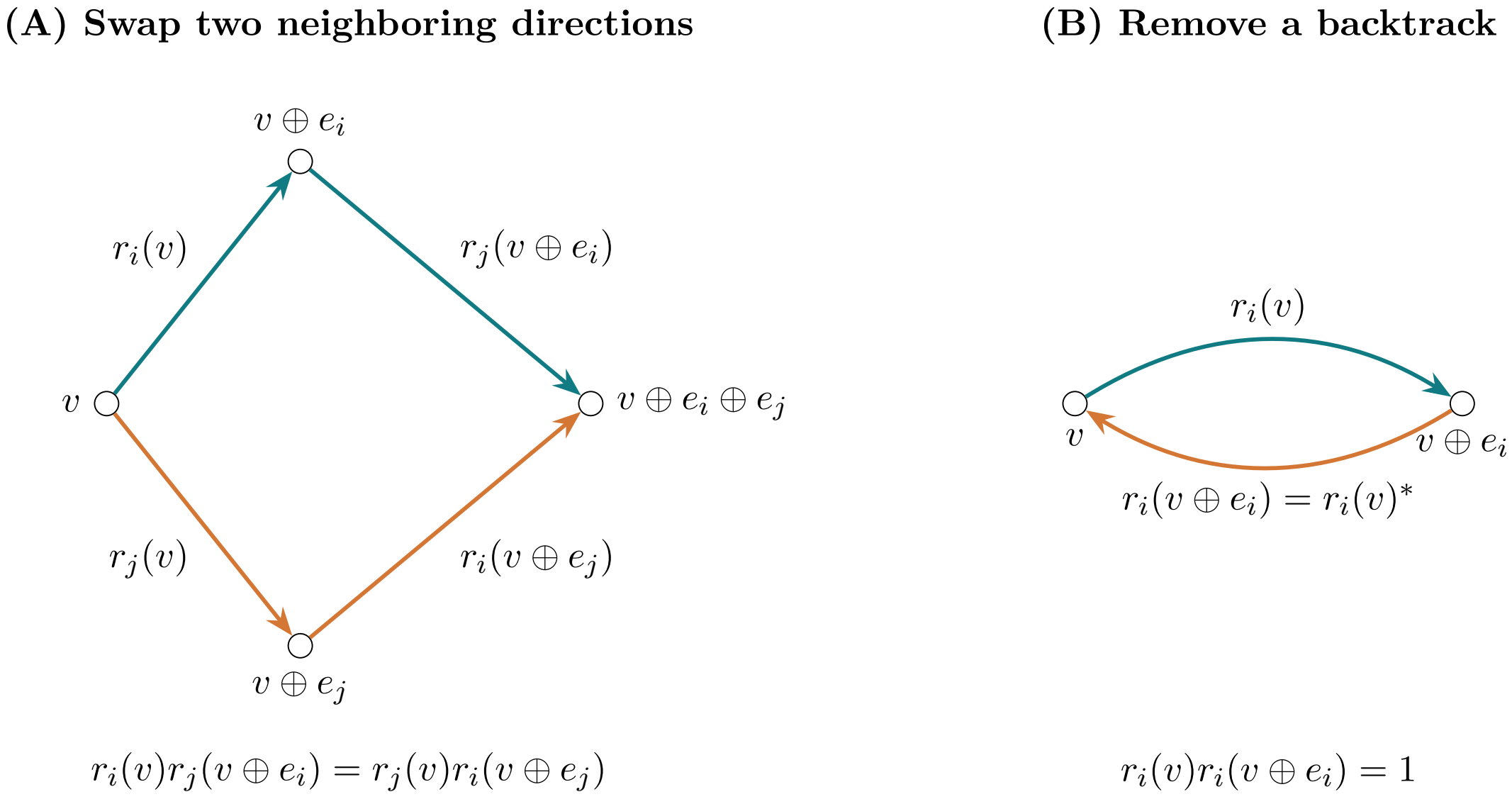

We now show that this value is independent of the choice of path.
Swapping two consecutive steps in distinct directions $i$ and $j$ leaves the vertex reached after the two steps unchanged.
By Eq.~\eqref{eq:exact-relative-square-consistency}, it also preserves the product of the phases for the two steps (Fig.~\ref{fig-r21-relative-path-independence}(A)).
Two consecutive steps in the same direction traverse an edge and then return along it, so their phase product is $1$ by Eq.~\eqref{eq:round-trip} (Fig.~\ref{fig-r21-relative-path-independence}(B)).
Removing these two steps therefore preserves the product along the path.
Using these two operations, any path can be reduced to one that takes a single step in each required direction in increasing order.
Since the endpoint is $x$, the directions that remain are exactly those for which $x_i=1$.
This path is determined by $x$ alone, so the value in Eq.~\eqref{eq:exact-vertex-phase-construction} is independent of the choice of path.

Thus, $u_x$ is uniquely determined for each vertex and satisfies $|u_x|=1$.
Appending an edge in direction $i$ to a path from $o$ to $x$ gives $u_{x\oplus e_i}=u_xr_i(x)$.
Hence, $r_i(x)=u_x^*u_{x\oplus e_i}$, and the original edge phase is
\begin{align}
a_i(x)
=
u_x^*u_{x\oplus e_i}\eta_i(x),
\qquad \forall x,i.
\end{align}
We now rephase each state vector by setting
\begin{align}
|\widetilde\psi_x\rangle
:=u_x^*|\psi_x\rangle.
\label{eq:exact-rephased-states}
\end{align}
This change leaves each density operator unchanged.
The nearest-neighbor overlaps then satisfy
\begin{align}
\sqrt n\,
\langle\widetilde\psi_x|
\widetilde\psi_{x\oplus e_i}\rangle
&=
u_xu_{x\oplus e_i}^*a_i(x)
=
\eta_i(x).
\label{eq:exact-gauge-fixed-edge-sign}
\end{align}
Thus, with these choices of phase, all nearest-neighbor overlaps match those of the canonical construction.

We define the diagonal unitary $D_u:=\operatorname{diag}(u_x)_x$.
Equation~\eqref{eq:exact-gauge-fixed-edge-sign} gives
\begin{align}
(D_uAD_u^\dagger)_{x,x\oplus e_i}
=
\frac{\eta_i(x)}{\sqrt n}.
\end{align}
All other entries are zero.
By Eq.~\eqref{eq:canonical-J}, the entries of $J$ in the canonical construction are
\begin{align}
J_{xy}=
\begin{cases}
\eta_i(x)/\sqrt n,&y=x\oplus e_i,\\
0,&\text{otherwise}.
\end{cases}
\end{align}
It follows that
\begin{align}
D_uAD_u^\dagger
=
J.
\label{eq:exact-signed-adjacency-identification}
\end{align}
Consequently, by rephasing the state vectors at each vertex, we make the edge operator coincide with $J$.

\subsection{Identification of the Canonical Strategy}
\label{subsec:exact_gram}
\label{subsec:exact_measurements}

In this subsection, we use the equality of the Gram matrices of the rephased and canonical state families to obtain a single unitary map relating the two families.
We then use the equality conditions for optimality to show that the same map also takes the canonical bit observables to Bob's bit observables, completing the proof of Theorem~\ref{thm:exact-rigidity}.

Using Eq.~\eqref{eq:exact-signed-adjacency-identification} and $K=I_N+A$, we obtain
\begin{align}
D_uKD_u^\dagger
&=I_N+D_uAD_u^\dagger=I_N+J=K^{\mathrm{can}}.
\end{align}
The last equality follows from Eq.~\eqref{eq:canonical-gram-matrix}.
It follows that
\begin{align}
K=D_u^\dagger K^{\mathrm{can}}D_u.
\end{align}
Thus, the Gram matrix of the optimal state family agrees with the canonical Gram matrix up to the choice of phase at each vertex.
Let $\widetilde\Psi:=\Psi D_u^\dagger$ be the operator whose columns are the rephased state vectors in Eq.~\eqref{eq:exact-rephased-states}.
Its Gram matrix is
\begin{align}
\widetilde\Psi^\dagger\widetilde\Psi
=
D_uKD_u^\dagger
=
K^{\mathrm{can}}.
\end{align}
Hence, for every pair of vertices $x,y$, we have
\begin{align}
\langle\widetilde\psi_x|\widetilde\psi_y\rangle
=
\langle\psi_x^{\mathrm{can}}|
\psi_y^{\mathrm{can}}\rangle.
\label{eq:exact-pairwise-gram-equality}
\end{align}
Let $\Psi_{\mathrm{can}}:\mathbb C^N\to\mathcal H_{\mathrm{can}}$ be the operator whose columns are the canonical state vectors.
The tight-frame identities \eqref{eq:canonical-tight-frame} and \eqref{eq:exact-tight-frame-identity} give
\begin{align}
\Psi_{\mathrm{can}}\Psi_{\mathrm{can}}^\dagger
&=2I_{\mathcal H_{\mathrm{can}}},
\qquad
\widetilde\Psi\widetilde\Psi^\dagger
=2I_{\mathcal H}.
\end{align}
Equality of the Gram matrices also gives
$\Psi_{\mathrm{can}}^\dagger\Psi_{\mathrm{can}}
=\widetilde\Psi^\dagger\widetilde\Psi$.
We define
\begin{align}
U
&:=\frac12\widetilde\Psi\Psi_{\mathrm{can}}^\dagger
.
\end{align}
We then have
\begin{align*}
U^\dagger U
&=\frac14\Psi_{\mathrm{can}}
  \widetilde\Psi^\dagger\widetilde\Psi
  \Psi_{\mathrm{can}}^\dagger
=\frac14
  \bigl(\Psi_{\mathrm{can}}\Psi_{\mathrm{can}}^\dagger\bigr)^2
=I_{\mathcal H_{\mathrm{can}}}.
\end{align*}
Since both spaces have dimension $d$, $U$ is unitary.
We also have
\begin{align}
U\Psi_{\mathrm{can}}
&=\frac12\widetilde\Psi
\Psi_{\mathrm{can}}^\dagger\Psi_{\mathrm{can}}
=\frac12\widetilde\Psi
  \widetilde\Psi^\dagger\widetilde\Psi
=\widetilde\Psi.
\end{align}
Comparing the $x$th columns of both sides gives
\begin{align}
|\widetilde\psi_x\rangle
&=U|\psi_x^{\mathrm{can}}\rangle
,\qquad \forall x.
\end{align}
Since $|\psi_x\rangle=u_x|\widetilde\psi_x\rangle$, we have
$|\psi_x\rangle=u_xU|\psi_x^{\mathrm{can}}\rangle$,
where $u_x=e^{i\theta_x}$ for some $\theta_x\in\mathbb R$.
The phase factor $u_x$ cancels in the density operator, so
\begin{align}
\rho_x
=
U\rho_x^{\mathrm{can}}U^\dagger
,\qquad \forall x.
\label{eq:exact-state-ensemble-identification}
\end{align}
Thus, a single unitary map takes the canonical state ensemble to the optimal state ensemble.

We next show that the same unitary map $U$ takes the canonical bit observables to Bob's bit observables.
By the definition of the bit operators, we have
\begin{align}
\Delta_i
&=
\frac1N\sum_x\chi_i(x)\rho_x
=
U\left(
\frac1N\sum_x\chi_i(x)\rho_x^{\mathrm{can}}
\right)U^\dagger
=
U\Delta_i^{\mathrm{can}}U^\dagger.
\end{align}
Equation~\eqref{eq:canonical-delta} then gives
\begin{align}
\Delta_i
=
\frac{\beta_\star}{d}
UO_i^{\mathrm{can}}U^\dagger.
\label{eq:exact-bit-operator-canonical-form}
\end{align}
Comparing this expression with Eqs.~\eqref{eq:exact-delta} and \eqref{eq:exact-actual-helstrom} and using $\beta_\star/d>0$, we obtain
\begin{align}
O_i=UO_i^{\mathrm{can}}U^\dagger
,\qquad \forall i\in[n].
\label{eq:exact-observable-identification}
\end{align}
Thus, the same unitary map that identifies the state family also identifies all the bit observables.
For the effects of the corresponding binary POVM,
$M_{y|i}=\frac12\left(I_{\mathcal H}+(-1)^yO_i\right)$,
Eq.~\eqref{eq:exact-observable-identification} and the definition of the canonical POVM in Eq.~\eqref{eq:canonical-bit-povm} give
\begin{align}
M_{y|i}
&=UM_{y|i}^{\mathrm{can}}U^\dagger,
\qquad \forall y\in\{0,1\},\ i\in[n].
\end{align}
In particular, the bit measurements in an optimal strategy are projective.

Using the state and observable identities \eqref{eq:exact-state-ensemble-identification} and \eqref{eq:exact-observable-identification}, we obtain
\begin{align}
\chi_i(x)\operatorname{Tr}(\rho_xO_i)
&=\chi_i(x)\operatorname{Tr}
  \left(U\rho_x^{\mathrm{can}}O_i^{\mathrm{can}}U^\dagger\right)
=\chi_i(x)\operatorname{Tr}
  \left(\rho_x^{\mathrm{can}}O_i^{\mathrm{can}}\right)
=\beta_\star,
\qquad \forall x,i.
\label{eq:exact-pointwise-bias-recovered}
\end{align}
The last equality follows from Eq.~\eqref{eq:canonical-pointwise-bias}.
Consequently, optimality of the average bias also implies that the decoding bias is the same for every input string $x$ and bit position $i$.

This completes the proof of Theorem~\ref{thm:exact-rigidity}.

\section{Discussion and Outlook}
\label{sec:discussion}

\subsection{What the Optimal Average Bias Determines}
\label{subsec:average_worstcase}

The average bias of an $(n,n-1)$-QRAC is a single quantity obtained by averaging over input strings and queried bit positions.
Nevertheless, if a fixed strategy attains the optimal value $\beta_\star=\sqrt{1-1/n}$ under the dimension constraint $\dim\mathcal H\le 2^{n-1}$, its encoding states and Bob's bit measurements are determined up to a single unitary map that preserves the labels of the input strings and bit positions (Theorem~\ref{thm:exact-rigidity}).
In particular, Eq.~\eqref{eq:exact-pointwise-bias-recovered} gives the same decoding success probability $(1+\beta_\star)/2$ for every input $x$ and bit position $i$.
Thus, when the average bias is optimal, a lower success probability for one input and bit position cannot be offset by a higher success probability for another.

The result identifies the states prepared by Alice and the effects of the binary POVM that Bob uses to decode the requested bit.
The full PGM in the proof is an auxiliary measurement determined by the encoding states; Bob is not assumed to decode the entire string.
Optimality makes each bit operator $\Delta_i$ invertible on the code space, so the Helstrom observable attaining the optimal bias for that bit is unique. This determines Bob's measurement.

Suppose Alice and Bob use shared randomness $\lambda$ independent of the input string and bit position and choose a fixed strategy $\mathcal S_\lambda$ based on its value.
If each $\mathcal S_\lambda$ satisfies the same dimension constraint, then $\bar b(\mathcal S_\lambda)\le\beta_\star$.
Therefore, if the overall average $\mathbb E_\lambda[\bar b(\mathcal S_\lambda)]$ equals $\beta_\star$, then $\bar b(\mathcal S_\lambda)=\beta_\star$ with probability $1$.
By Theorem~\ref{thm:exact-rigidity}, each such conditional strategy is unitarily equivalent to the canonical Clifford strategy, although the unitary map $U_\lambda$ implementing this equivalence may depend on $\lambda$.

\subsection{Nonuniqueness with One Fewer Qubit}
\label{subsec:discussion_rigidity_boundary}

For $(n,n-1)$-QRACs, optimality of the average bias determines the Gram matrix of the encoding state vectors up to the phase choice for each vector.
Indeed, state vectors corresponding to inputs at Hamming distance at least $2$ are orthogonal, and the magnitude of the inner product between state vectors corresponding to adjacent inputs is fixed at $1/\sqrt n$ (Eq.~\eqref{eq:exact-uniform-edge-overlap}).
Furthermore, the products of inner products along the two paths connecting opposite vertices of each square face cancel.
This allows us to rephase the state vectors so that all inner products match those of the canonical Clifford construction (Eq.~\eqref{eq:exact-pairwise-gram-equality}).

In contrast, for $(n,n-2)$-QRACs, the magnitudes of the inner products between encoding state vectors can vary while both the optimal average bias and all conditional probabilities $\Pr(Y=y\mid x,i)$ observed in the QRAC remain fixed (Theorem~\ref{thm:nm2-identical-statistics}).
In Appendix~\ref{app:nonrigidity_n_minus_two}, we generalize the equally spaced angle configuration used by Akibue et al.\ \cite{akibue2026} to construct a continuous family of strategies.

In this family, the squared magnitude of the inner product between the state vectors for inputs $x$ and $x\oplus e_i\oplus e_j$ with $i\neq j$ depends on the angle difference $\theta_i-\theta_j$ (Eq.~\eqref{eq:nm2-distance-two-overlap}).
Permutations of bit positions relabel the individual pairs of directions $(i,j)$.
The quantity $F(\boldsymbol\theta)$, defined from all pairs of directions in Eq.~\eqref{eq:nm2-scalar-invariant}, is invariant under the equivalence transformations in Sec.~\ref{subsec:equivalence} and varies strictly monotonically with the parameter of this family for each $n\ge4$.
Thus, distinct parameter values give inequivalent strategies, and even the readout statistics for every input string and every queried bit position cannot distinguish the strategies in this family.
Whether the construction in the appendix exhausts all equivalence classes of optimal strategies remains an open classification problem.

\subsection{Stability Near the Optimal Bias
}
\label{subsec:discussion_exact_robust}

For $(n,n-1)$-QRACs, the next question is how far the encoding states and Bob's measurements can be from those of the canonical Clifford strategy when a fixed strategy has average bias $\bar b\ge\beta_\star-\varepsilon$.
The exact rigidity theorem (Theorem~\ref{thm:exact-rigidity}) identifies the states and measurements using a single unitary map.
A quantitative extension should therefore bound the deviations of both the states and the measurements under the same unitary map.

Corollary~\ref{cor:near-optimal-locality} gives bounds on two structural quantities directly in terms of the average-bias deficit $\varepsilon$.
Indeed, if $\bar b\ge\beta_\star-\varepsilon\ge0$, then $\beta_\star^2-\bar b^2\le 2\beta_\star\varepsilon$.
The probability that the full PGM returns a string at Hamming distance at least $2$ from the input is therefore at most $n\beta_\star\varepsilon$, and the optimal bias for guessing the parity of all $n$ input bits is at most $\sqrt{2n\beta_\star\varepsilon}$.

To identify the code states quantitatively from the average bias, we need to distinguish the error averaged over inputs from the maximum error over all inputs.
As $n$ grows, the average-bias deficit $\varepsilon:=\beta_\star-\bar b$ can decrease exponentially while the maximum error over inputs remains bounded below by a positive constant.
To see this, keep the bit measurements of the canonical Clifford strategy and replace only the state for input $0^n$ by $\rho'_{0^n}:=\rho_{1^n}^{\mathrm{can}}$, with $\rho'_x:=\rho_x^{\mathrm{can}}$ for all other inputs.
By Eq.~\eqref{eq:canonical-pointwise-bias}, the bias for every bit at input $0^n$ changes from $\beta_\star$ to $-\beta_\star$.
The resulting deficit in the average bias is only
\begin{align*}
\varepsilon=\beta_\star-\bar b=\frac{2\beta_\star}{2^n}.
\end{align*}

The canonical states $\rho_{0^n}^{\mathrm{can}}$ and $\rho_{1^n}^{\mathrm{can}}$ are orthogonal because their inputs are at Hamming distance $n\ge2$, so their trace distance is $1$.
In the modified strategy, $\rho'_{0^n}=\rho'_{1^n}$.
Thus, for any common unitary $U$, the triangle inequality implies that the trace distance from the corresponding conjugated canonical state is at least $1/2$ for at least one of the inputs $0^n$ and $1^n$.
Hence,
\begin{align*}
\max_x \frac12\bigl\|\rho'_x-U\rho_x^{\mathrm{can}}U^\dagger\bigr\|_1\ge \frac12.
\end{align*}
Choosing $U=I$ gives an average trace distance of $2^{-n}$ over the inputs.
In this example, $\varepsilon$ decreases exponentially with $n$, while the maximum error is always at least $1/2$.
Consequently, for any fixed $\alpha>0$, a bound of the form $\operatorname{poly}(n)\varepsilon^\alpha$ on the maximum error over all inputs cannot hold uniformly in $n$.
A natural next step toward robust self-testing is therefore to use a single unitary map to bound both the input-averaged error of the code states and the error of Bob's measurements as functions of $\varepsilon$ and $n$.

\section*{Author contributions and use of AI}

The author conducted the research and prepared the manuscript. ChatGPT (OpenAI) was used to assist with mathematical verification and manuscript preparation. The author takes full responsibility for the content of the work.

\appendix
\section{Notation and Technical Preliminaries}
\label{app:preliminaries}

This appendix summarizes the norm conventions, the spectral representation of binary Helstrom measurements, spectral decompositions and generalized inverses of positive semidefinite operators, and trace identities with their equality conditions used in the main text.
All Hilbert spaces considered below are finite-dimensional.

\subsection{Norm Conventions and Basic Inequalities}
\label{app:norms}

For an operator $A$, we define the trace norm, Hilbert--Schmidt norm, and operator norm, respectively, by
\begin{align}
\|A\|_1
&:=
\operatorname{Tr}\sqrt{A^\dagger A},
\\
\|A\|_2
&:=
\sqrt{\operatorname{Tr}(A^\dagger A)},
\\
\|A\|_\infty
&:=
\sup_{\|v\|=1}\|Av\|.
\end{align}
In particular, if $A$ is Hermitian with eigenvalues $\{\lambda_k\}_k$ counted with multiplicity, then
\begin{align}
\|A\|_1=\sum_k|\lambda_k|,
\qquad
\|A\|_2^2=\sum_k|\lambda_k|^2,
\qquad
\|A\|_\infty=\max_k|\lambda_k|.
\end{align}

We define the Hilbert--Schmidt inner product on the space of operators by
$\langle A,B\rangle_{\mathrm{HS}}:=\operatorname{Tr}(A^\dagger B)$.
The Cauchy--Schwarz inequality for this inner product gives
\begin{align}
|\operatorname{Tr}(A^\dagger B)|
\le
\|A\|_2\|B\|_2.
\end{align}
If $A$ and $B$ are both nonzero, equality holds if and only if they are linearly dependent.
In particular, if $A$ and $B$ are Hermitian and $\operatorname{Tr}(AB)>0$, then equality implies $B=cA$ for some real $c>0$.

Duality between the trace norm and the operator norm gives
\begin{align}
\|A\|_1
=
\max_{\|B\|_\infty\le1}
|\operatorname{Tr}(B^\dagger A)|.
\label{eq:app-trace-norm-duality}
\end{align}
It follows that
\begin{align}
|\operatorname{Tr}(B^\dagger A)|
\le
\|B\|_\infty\|A\|_1.
\end{align}
If $A$ is Hermitian, we can write
\begin{align}
\|A\|_1
=
\max_{\substack{O=O^\dagger\\\|O\|_\infty\le1}}
\operatorname{Tr}(AO).
\label{eq:app-hermitian-trace-duality}
\end{align}
Indeed, let $A=\sum_k\lambda_k|k\rangle\langle k|$ be the spectral decomposition of $A$ and define its sign operator by
\begin{align}
\operatorname{sign}(A)
:=
\sum_{\lambda_k\neq0}
\operatorname{sgn}(\lambda_k)
|k\rangle\langle k|.
\end{align}
This operator acts as zero on the zero eigenspace of $A$.
Its operator norm is at most $1$, and it satisfies
\begin{align}
\operatorname{Tr}\!\left(A\operatorname{sign}(A)\right)
=
\sum_k|\lambda_k|
=
\|A\|_1.
\end{align}

\subsection{Spectral Representation of the Binary Helstrom Measurement}
\label{app:binary-helstrom-spectral}

We give the spectral representation of the Helstrom measurement used in Sec.~\ref{subsec:bit_helstrom} and describe the freedom in choosing the measurement on the zero eigenspace.
Write the spectral decomposition of the bit operator as
\begin{align}
\Delta_i
&=\sum_k\lambda_{i,k}|u_{i,k}\rangle\langle u_{i,k}|.
\end{align}
Let $P_{i,+}$, $P_{i,-}$, and $P_{i,0}$ denote the projectors onto the subspaces corresponding to the positive, negative, and zero eigenvalues, respectively.
Any Hermitian contraction on the zero eigenspace gives the same optimal bias.
As an example, consider the case in which the observable acts as a scalar on that subspace.
For $\operatorname{sign}(0)=c\in[-1,1]$, define
\begin{align}
O_i^{(c)}
&:=P_{i,+}-P_{i,-}+cP_{i,0}.
\end{align}
The corresponding binary POVM has effects
\begin{align}
M_{0|i}^{(c)}
&=\frac{I+O_i^{(c)}}2
=P_{i,+}+\frac{1+c}{2}P_{i,0},\\
M_{1|i}^{(c)}
&=\frac{I-O_i^{(c)}}2
=P_{i,-}+\frac{1-c}{2}P_{i,0}.
\end{align}
On the zero eigenspace, the measurement returns outcomes $0$ and $1$ with probabilities $(1+c)/2$ and $(1-c)/2$, respectively.
Since $\Delta_iP_{i,0}=0$, the achieved bias is
\begin{align}
\operatorname{Tr}(\Delta_iO_i^{(c)})
&=\sum_k|\lambda_{i,k}|
=\|\Delta_i\|_1.
\end{align}
Thus, every choice of $c\in[-1,1]$ attains the same optimal Helstrom bias.

In the main text, we take $\operatorname{sign}(0)=0$, corresponding to $c=0$, and set
$O_i^{\mathrm H}:=O_i^{(0)}$ and $M_{y|i}^{\mathrm H}:=M_{y|i}^{(0)}$.
With this choice, the two outcomes are equally likely on the zero eigenspace.

\subsection{Spectral Decomposition and Generalized Inverses}
\label{app:moore_penrose}

Let $\lambda_k>0$ be the positive eigenvalues of a positive semidefinite operator $A$, and let $|k\rangle$ be the corresponding orthonormal eigenvectors.
We write
\begin{align}
A=\sum_{\lambda_k>0}\lambda_k|k\rangle\langle k|,
\qquad
\mathcal H_A:=\operatorname{span}\{|k\rangle:\lambda_k>0\},
\qquad
\Pi_A:=\sum_{\lambda_k>0}|k\rangle\langle k|.
\end{align}
The operator $\Pi_A$ is the projector onto $\mathcal H_A$.
For $\alpha>0$, we define the inverse power by
\begin{align}
A^{-\alpha}
:=
\sum_{\lambda_k>0}
\lambda_k^{-\alpha}|k\rangle\langle k|.
\end{align}
This is the usual inverse power on $\mathcal H_A$ and acts as zero on the zero eigenspace of $A$.
In particular, $A^{-1}$ is the Moore--Penrose pseudoinverse.

With this convention,
\begin{align}
A^\alpha A^{-\alpha}
=
A^{-\alpha}A^\alpha
=
\Pi_A.
\end{align}
Thus, for any operator $B$ satisfying $B=\Pi_A B\Pi_A$, we have
\begin{align}
B
=
A^\alpha
\left(
A^{-\alpha}BA^{-\alpha}
\right)
A^\alpha.
\label{eq:app-support-congruence}
\end{align}

We next apply this convention to the average state $S=N^{-1}\sum_x\rho_x$.
We first verify that the encoding states $\rho_x$ and the bit operators $\Delta_i$ act as zero on the orthogonal complement of $\mathcal H_S$.
Let $|v\rangle$ be any vector orthogonal to $\mathcal H_S$.
Since $S|v\rangle=0$, we have
\begin{align}
0
&=\langle v|S|v\rangle
=\frac1N\sum_x\langle v|\rho_x|v\rangle
=\frac1N\sum_x\|\rho_x^{1/2}|v\rangle\|^2.
\end{align}
Each summand is nonnegative, so $\rho_x^{1/2}|v\rangle=0$ and hence $\rho_x|v\rangle=0$ for every $x$.
For any vector $|w\rangle$, the vector $(I-\Pi_S)|w\rangle$ is orthogonal to $\mathcal H_S$, so $\rho_x(I-\Pi_S)|w\rangle=0$.
Thus, $\rho_x=\rho_x\Pi_S$.
Taking adjoints and using $\rho_x^\dagger=\rho_x$ and $\Pi_S^\dagger=\Pi_S$ also gives $\rho_x=\Pi_S\rho_x$.
Combining these identities gives
\begin{align}
\rho_x=\Pi_S\rho_x\Pi_S
,\qquad \forall x.
\end{align}
By the definition of the bit operator in Eq.~\eqref{eq:delta-i-def}, we also have
\begin{align}
\Delta_i
&=\frac1N\sum_x\chi_i(x)\rho_x\\
&=\Pi_S
\left(\frac1N\sum_x\chi_i(x)\rho_x\right)
  \Pi_S\\
&=\Pi_S\Delta_i\Pi_S.
\end{align}
Thus, both $\rho_x$ and $\Delta_i$ can be treated as operators on $\mathcal H_S$.
We can therefore substitute $A=S$, $B=\Delta_i$, and $\alpha=1/4$ into Eq.~\eqref{eq:app-support-congruence} to obtain
\begin{align}
\Delta_i
&=
S^{1/4}
\left(
S^{-1/4}\Delta_iS^{-1/4}
\right)
S^{1/4}.
\end{align}

The PGM completeness relation \eqref{eq:pgm-completeness} follows from the inverse-power identity
\begin{align}
S^{-1/2}SS^{-1/2}=\Pi_S.
\end{align}
The PGM is a POVM on $\mathcal H_S$, with $\Pi_S$ serving as the identity on this subspace.
We distinguish this identity from the identity on the full space $\mathcal H$.

\subsection{Trace Identities and Equality Conditions}
\label{app:trace_inequalities}

First, for positive semidefinite operators $A$ and $B$, we have
\begin{align}
\operatorname{Tr}(AB)
=
\|A^{1/2}B^{1/2}\|_2^2
\ge0.
\end{align}
Thus,
\begin{align}
\operatorname{Tr}(AB)=0
\quad\Longleftrightarrow\quad
AB=0.
\label{eq:app-zero-trace-product}
\end{align}
Indeed, if $\operatorname{Tr}(AB)=0$, then $A^{1/2}B^{1/2}=0$.
Multiplying by $A^{1/2}$ on the left and by $B^{1/2}$ on the right gives $AB=0$.
The converse follows immediately.

Next, for a Hermitian operator $O$ and a positive semidefinite operator $S$, we have the following identity, where $[A,B]:=AB-BA$:
\begin{align}
\operatorname{Tr}(O^2S)
-
\operatorname{Tr}(OS^{1/2}OS^{1/2})
=
\frac12\|[O,S^{1/2}]\|_2^2.
\label{eq:app-commutator-trace-identity}
\end{align}
Expanding the squared Hilbert--Schmidt norm of the commutator gives
\begin{align}
\|[O,S^{1/2}]\|_2^2
&=
\operatorname{Tr}\!\left[
(S^{1/2}O-OS^{1/2})
(OS^{1/2}-S^{1/2}O)
\right]
\\
&=
2\operatorname{Tr}(O^2S)
-
2\operatorname{Tr}(OS^{1/2}OS^{1/2}).
\end{align}

Equation~\eqref{eq:app-commutator-trace-identity} gives
\begin{align}
\operatorname{Tr}(OS^{1/2}OS^{1/2})
\le
\operatorname{Tr}(O^2S).
\end{align}
Equality holds if and only if $[O,S^{1/2}]=0$.
Since $S$ and $S^{1/2}$ have the same eigenspace decomposition, this is also equivalent to $[O,S]=0$.

Next, let $A$ be an invertible Hermitian operator and let $O$ satisfy $O=O^\dagger$ and $\|O\|_\infty\le1$.
Then
\begin{align}
\operatorname{Tr}(AO)=\|A\|_1
\quad\Longleftrightarrow\quad
O=\operatorname{sign}(A).
\label{eq:app-unique-helstrom-observable}
\end{align}
The reverse implication follows because the sign operator attains the maximum in Eq.~\eqref{eq:app-hermitian-trace-duality}.

For the forward implication, let $\lambda_k$ be the eigenvalues of $A$ (all nonzero since $A$ is invertible) and $|k\rangle$ the corresponding orthonormal eigenvectors.
By assumption,
\begin{align}
0
&=
\|A\|_1-\operatorname{Tr}(AO)
=
\sum_k|\lambda_k|
\left[
1-\operatorname{sgn}(\lambda_k)
\langle k|O|k\rangle
\right].
\end{align}
Each summand is nonnegative and $|\lambda_k|>0$, so
\begin{align}
\langle k|O|k\rangle
&=\operatorname{sgn}(\lambda_k),
\qquad \forall k.
\end{align}
Let $\varepsilon_k:=\operatorname{sgn}(\lambda_k)\in\{+1,-1\}$.
Since $O$ is Hermitian and $\|O\|_\infty\le1$, we have $I-\varepsilon_k O\succeq0$.
Moreover,
\begin{align}
\|(I-\varepsilon_k O)^{1/2}|k\rangle\|^2
&=\langle k|(I-\varepsilon_k O)|k\rangle
=1-\varepsilon_k^2
=0.
\end{align}
Thus, $(I-\varepsilon_k O)^{1/2}|k\rangle=0$ and hence $(I-\varepsilon_k O)|k\rangle=0$.
It follows that
\begin{align}
O|k\rangle
&=\varepsilon_k|k\rangle
=\operatorname{sgn}(\lambda_k)|k\rangle.
\end{align}
Since $A$ is invertible, these eigenvectors form a basis of the full space.
Therefore, $O=\operatorname{sign}(A)$.

\section{Supplementary Calculations for the Canonical Clifford QRAC}
\label{app:canonical_clifford}

This appendix gives the detailed calculations for the canonical Clifford QRAC constructed in Section~\ref{subsec:canonical_qrac}.
We derive the identity for the square of the compressed bit operator and calculate the decoding bias for each input string and bit position.

Throughout this appendix, let $n\ge2$, $N=2^n$, and $d=N/2$.
We distinguish operators on $\mathcal H_{\mathrm{can}}$, the eigenspace of $P_0$ with eigenvalue $1$, from operators on the auxiliary Hilbert space $\mathbb C^N$.

\subsection{Square of the Compressed Bit Operator}
\label{app:compressed-bit-proof}

We directly calculate the square of the compressed operator $P_0D_iP_0$ used in Section~\ref{subsubsec:canonical_bit_observables}.
Here, $D_i$ is the bit-sign operator on the auxiliary space defined in Eq.~\eqref{eq:canonical-Di}.
We use $D_i=Z_i$ and $T_j=Z_1\cdots Z_{j-1}X_j$.
When $i=j$, we have $Z_iX_iZ_i=-X_i$.
When $i\ne j$, $Z_i$ commutes with $T_j$.
Therefore,
\begin{align}
D_iT_jD_i
=
\begin{cases}
-T_i,&j=i,\\
T_j,&j\neq i.
\end{cases}
\label{eq:Di-reflects-Tj}
\end{align}
The definition of $J$ then gives
\begin{align}
D_iJD_i
&=
\frac1{\sqrt n}
\sum_{j=1}^nD_iT_jD_i
=
\frac1{\sqrt n}
\left(
\sum_{j\neq i}T_j-T_i
\right)
=
J-\frac{2}{\sqrt n}T_i.
\label{eq:DiJDi}
\end{align}
The Clifford anticommutation relations in Eq.~\eqref{eq:clifford-relations} also give
\begin{align}
JT_i+T_iJ
&=
\frac1{\sqrt n}
\sum_{j=1}^n
(T_jT_i+T_iT_j)
=
\frac{2}{\sqrt n}I_N.
\label{eq:JTi-anticommutator}
\end{align}
We multiply both sides of Eq.~\eqref{eq:JTi-anticommutator} by $P_0$ on the left and on the right.
Since $P_0$ projects onto the $+1$ eigenspace of $J$, we have $JP_0=P_0J=P_0$.
It follows that
\begin{align}
P_0T_iP_0
=
\frac1{\sqrt n}P_0.
\label{eq:P0TiP0}
\end{align}

We now consider the compression $P_0D_iP_0$ of the bit-sign operator $D_i$ to $\mathcal H_{\mathrm{can}}$.
Using Eqs.~\eqref{eq:canonical-projector}, \eqref{eq:DiJDi}, and \eqref{eq:P0TiP0}, we obtain
\begin{align}
(P_0D_iP_0)^2
&=
P_0D_iP_0D_iP_0
\\
&=
\frac12
P_0D_i(I_N+J)D_iP_0
\\
&=
\frac12
P_0(I_N+D_iJD_i)P_0
\\
&=
\frac12
P_0
\left(
I_N+J-\frac{2}{\sqrt n}T_i
\right)
P_0
\\
&=
P_0-\frac1{\sqrt n}P_0T_iP_0
\\
&=
\left(1-\frac1n\right)P_0.
\label{eq:app-canonical-compressed-square}
\end{align}

\subsection{Pointwise decoding bias}
\label{app:canonical_pointwise_bias}

Using Eqs.~\eqref{eq:canonical-code-vector} and \eqref{eq:canonical-bit-observable} together with $P_0^2=P_0$, we obtain
\begin{align}
\operatorname{Tr}\!\left(
\rho_x^{\mathrm{can}}O_i^{\mathrm{can}}
\right)
=
2\beta_\star^{-1}
\langle x|P_0D_iP_0|x\rangle.
\label{eq:app-canonical-readout-start}
\end{align}
Substituting $P_0=(I_N+J)/2$ gives
\begin{align}
\langle x|P_0D_iP_0|x\rangle
&=
\frac14
\langle x|
\left(
D_i+JD_i+D_iJ+JD_iJ
\right)
|x\rangle.
\label{eq:app-canonical-readout-expansion}
\end{align}
Since $D_i$ is diagonal in the computational basis and $J$ is a linear combination of signed single-bit flips, the mixed terms vanish:
\begin{align}
\langle x|JD_i|x\rangle
=
\langle x|D_iJ|x\rangle
=
0.
\label{eq:app-canonical-mixed-terms-zero}
\end{align}

For the remaining term, Eq.~\eqref{eq:canonical-J} gives
\begin{align}
\langle x|JD_iJ|x\rangle
&=
\frac1n
\sum_{j,k=1}^n
\langle x|T_jD_iT_k|x\rangle
=
\frac1n
\sum_{j=1}^n
\langle x|T_jD_iT_j|x\rangle.
\end{align}
In the last equality, the terms with $j\neq k$ map $|x\rangle$ to a signed computational basis vector whose label is at Hamming distance $2$ from $x$, so these terms contribute zero to the diagonal matrix element.
Equation~\eqref{eq:Di-reflects-Tj} and $T_j^2=I_N$ give
\begin{align}
T_jD_iT_j
=
\begin{cases}
-D_i,&j=i,\\
D_i,&j\neq i.
\end{cases}
\end{align}
Thus, the diagonal matrix element of $JD_iJ$ is
\begin{align}
\langle x|JD_iJ|x\rangle
&=
\frac{(n-1)-1}{n}
\langle x|D_i|x\rangle
=
\left(1-\frac2n\right)\chi_i(x).
\label{eq:app-canonical-JDiJ-value}
\end{align}

Combining Eqs.~\eqref{eq:app-canonical-readout-expansion}, \eqref{eq:app-canonical-mixed-terms-zero}, and \eqref{eq:app-canonical-JDiJ-value} yields
\begin{align}
\langle x|P_0D_iP_0|x\rangle
&=
\frac14
\left[
1+\left(1-\frac2n\right)
\right]\chi_i(x)
=
\frac{\beta_\star^2}{2}\chi_i(x).
\end{align}
Substituting this expression into Eq.~\eqref{eq:app-canonical-readout-start} gives the pointwise decoding bias
\begin{align}
\chi_i(x)
\operatorname{Tr}\!\left(
\rho_x^{\mathrm{can}}O_i^{\mathrm{can}}
\right)
=
\beta_\star,
\qquad \forall x,i.
\end{align}
Thus, the canonical Clifford QRAC achieves the same decoding bias $\beta_\star$ for every input string and bit position.
The corresponding success probability is
\begin{align}
\Pr(Y=x_i\mid x,i)
=
\frac{1+\beta_\star}{2},
\qquad \forall x,i.
\end{align}
In particular, the average bias is also $\bar b^{\mathrm{can}}=\beta_\star$.

\section{Invariance of the Average Bias under Strategy Equivalence}
\label{app:equivalence-score-proof}

The strategy equivalence transformations defined in the main text consist of the following three operations:
\begin{enumerate}
\item
\emph{Bit flips.}
For a fixed $t\in\{0,1\}^n$, map the input as $x\mapsto x\oplus t$.
When the $i$th bit is flipped, the outcome labels $0$ and $1$ for its estimate are also exchanged.
The corresponding observable is therefore multiplied by $(-1)^{t_i}$.

\item
\emph{Permutation of bit positions.}
For $\pi\in S_n$, map the input as $x\mapsto\pi(x)$ and the queried bit position as $i\mapsto\pi(i)$.

\item
\emph{Common unitary or antiunitary transformation.}
Conjugate all states and observables by the same map $\Theta$.
\end{enumerate}
We show that the combined transformation preserves the bias averaged uniformly over input strings and bit positions.
By Eqs.~\eqref{eq:strategy-equivalence-states} and \eqref{eq:strategy-equivalence-observables}, the transformed strategy $\mathcal S'=(\{\rho'_x\},\{O'_i\})$ is defined by
\begin{align*}
\rho'_x
&=\Theta\rho_{\pi(x\oplus t)}\Theta^{-1},\\
O'_i
&=(-1)^{t_i}\Theta O_{\pi(i)}\Theta^{-1}.
\end{align*}

We first verify that conjugating the state and observable by the same map preserves the expectation value.
If $\Theta$ is unitary, then
\begin{align*}
\operatorname{Tr}\!\left[
(\Theta\rho\Theta^{-1})(\Theta O\Theta^{-1})
\right]
&=\operatorname{Tr}\!\left(\Theta\rho O\Theta^{-1}\right)
=\operatorname{Tr}(\rho O).
\end{align*}
If $\Theta$ is antiunitary, then
\begin{align*}
\operatorname{Tr}\!\left[
(\Theta\rho\Theta^{-1})(\Theta O\Theta^{-1})
\right]
&=\overline{\operatorname{Tr}(\rho O)}.
\end{align*}
Since $\rho$ and $O$ are Hermitian, $\operatorname{Tr}(\rho O)$ is real.
Thus, the expectation value is also preserved when $\Theta$ is antiunitary.

We next substitute the definitions of the transformed state and observable:
\begin{align*}
\chi_i(x)\operatorname{Tr}(\rho'_xO'_i)
&=\chi_i(x)\operatorname{Tr}\!\left[
\bigl(\Theta\rho_{\pi(x\oplus t)}\Theta^{-1}\bigr)
\bigl((-1)^{t_i}\Theta O_{\pi(i)}\Theta^{-1}\bigr)
\right]\\
&=(-1)^{t_i}\chi_i(x)
\operatorname{Tr}\!\left[
\bigl(\Theta\rho_{\pi(x\oplus t)}\Theta^{-1}\bigr)
\bigl(\Theta O_{\pi(i)}\Theta^{-1}\bigr)
\right]\\
&=(-1)^{t_i}\chi_i(x)
\operatorname{Tr}\!\left(
\rho_{\pi(x\oplus t)}O_{\pi(i)}
\right),
\end{align*}
where the factor $(-1)^{t_i}$ comes from the definition of $O'_i$, and the last equality uses invariance of the expectation value under conjugation.
The definition of the bit permutation in Eq.~\eqref{eq:bit-permutation-action} gives
\begin{align*}
\chi_{\pi(i)}\bigl(\pi(x\oplus t)\bigr)
&=(-1)^{[\pi(x\oplus t)]_{\pi(i)}}
=(-1)^{x_i+t_i}
=(-1)^{t_i}\chi_i(x).
\end{align*}
Thus, the decoding bias of the transformed strategy for input string $x$ and bit position $i$ equals that of the original strategy for input string $\pi(x\oplus t)$ and bit position $\pi(i)$:
\begin{align*}
\chi_i(x)\operatorname{Tr}(\rho'_xO'_i)
&=\chi_{\pi(i)}\bigl(\pi(x\oplus t)\bigr)
\operatorname{Tr}\!\left(
\rho_{\pi(x\oplus t)}O_{\pi(i)}
\right).
\end{align*}
The map $(x,i)\mapsto(\pi(x\oplus t),\pi(i))$ is a bijection on $\{0,1\}^n\times[n]$.
Using the definition of the average bias in Eq.~\eqref{eq:natural-qrac-score}, we reindex the sum by setting $x'=\pi(x\oplus t)$ and $j=\pi(i)$, obtaining
\begin{align*}
\bar b(\mathcal S')
&=\frac1{nN}\sum_{x,i}
\chi_i(x)\operatorname{Tr}(\rho'_xO'_i)\\
&=\frac1{nN}\sum_{x,i}
\chi_{\pi(i)}\bigl(\pi(x\oplus t)\bigr)
\operatorname{Tr}\!\left(
\rho_{\pi(x\oplus t)}O_{\pi(i)}
\right)\\
&=\frac1{nN}\sum_{x',j}
\chi_j(x')\operatorname{Tr}(\rho_{x'}O_j)\\
&=\bar b(\mathcal S).
\end{align*}
Thus, the strategy equivalence transformation obtained by combining the three operations preserves the average bias $\bar b$.

\section{Binary PGM Square Law: Detailed Proofs}
\label{app:pgm-proofs}

This appendix gives detailed derivations of the binary PGM square law and its equality conditions stated in Section~\ref{subsec:square_law_inequality}.

\subsection{Proof of the Binary PGM Square Law}
\label{app:pgm-square-law-proof}

We prove Eq.~\eqref{eq:binary-pgm-square-law} in Section~\ref{subsec:square_law_inequality} using the generalized inverse powers defined from the positive eigenvalues of $S$ and the Cauchy--Schwarz inequality for the Hilbert--Schmidt inner product.

\begin{proof}

Equation~\eqref{eq:encoding-support} and the definition of the bit operator in Eq.~\eqref{eq:delta-i-def} give $\Delta_i=\Pi_S\Delta_i\Pi_S$.
We can therefore write
\begin{align}
\Delta_i
=
S^{1/4}
\left(
S^{-1/4}\Delta_iS^{-1/4}
\right)
S^{1/4}.
\end{align}
The optimal bias attained by the Helstrom measurement is then
\begin{align}
b_i^{\mathrm H}
&=
\operatorname{Tr}\!\left(
O_i^{\mathrm H}\Delta_i
\right)
\\
&=
\operatorname{Tr}\!\left[
O_i^{\mathrm H}
S^{1/4}
\left(
S^{-1/4}\Delta_iS^{-1/4}
\right)
S^{1/4}
\right]
\\
&=
\operatorname{Tr}\!\left[
\left(
S^{1/4}
O_i^{\mathrm H}
S^{1/4}
\right)
\left(
S^{-1/4}
\Delta_i
S^{-1/4}
\right)
\right].
\end{align}
Applying the Cauchy--Schwarz inequality for the Hilbert--Schmidt inner product (Appendix~\ref{app:norms}) and using Eq.~\eqref{eq:pgm-bias-hs}, we obtain
\begin{align}
b_i^{\mathrm H}
&\le
\left\|
S^{1/4}
O_i^{\mathrm H}
S^{1/4}
\right\|_2
\left\|
S^{-1/4}
\Delta_i
S^{-1/4}
\right\|_2
=
\left\|
S^{1/4}
O_i^{\mathrm H}
S^{1/4}
\right\|_2\sqrt{b_i^{\mathrm{PGM}}}.
\label{eq:square-law-cauchy-schwarz}
\end{align}

We next show that $\|S^{1/4}O_i^{\mathrm H}S^{1/4}\|_2\le1$.
The square of this norm is
\begin{align}
\left\|
S^{1/4}
O_i^{\mathrm H}
S^{1/4}
\right\|_2^2
&=
\operatorname{Tr}\!\left(
O_i^{\mathrm H}
S^{1/2}
O_i^{\mathrm H}
S^{1/2}
\right).
\end{align}
Applying the commutator trace identity \eqref{eq:app-commutator-trace-identity} with $O=O_i^{\mathrm H}$ gives
\begin{align}
\operatorname{Tr}\!\left(
O_i^{\mathrm H}
S^{1/2}
O_i^{\mathrm H}
S^{1/2}
\right)
&\le
\operatorname{Tr}\!\left(
(O_i^{\mathrm H})^2S
\right).
\end{align}
Since the Helstrom observable satisfies $\|O_i^{\mathrm H}\|_\infty\le1$, we have
\begin{align}
\operatorname{Tr}\!\left(
(O_i^{\mathrm H})^2S
\right)
\le
\operatorname{Tr}S
=
1.
\end{align}
Combining these bounds yields
\begin{align}
\left\|
S^{1/4}
O_i^{\mathrm H}
S^{1/4}
\right\|_2
\le
1.
\label{eq:square-law-first-factor-bound}
\end{align}
Substituting this norm bound into Eq.~\eqref{eq:square-law-cauchy-schwarz} gives $(b_i^{\mathrm H})^2\le b_i^{\mathrm{PGM}}$.
\end{proof}

\subsection{Equality Conditions for the Binary PGM Square Law}
\label{app:pgm-equality-proof}

Suppose that $b_i^{\mathrm H}>0$ and that equality holds in the binary PGM square law, so that $b_i^{\mathrm{PGM}}=(b_i^{\mathrm H})^2$.
We examine the equality conditions at each step of the proof.
See Appendix~\ref{app:moore_penrose} for the spectral decomposition of the average state and the convention for generalized inverse powers.

In the previous subsection, Eqs.~\eqref{eq:square-law-cauchy-schwarz} and \eqref{eq:square-law-first-factor-bound} gave
\begin{align}
b_i^{\mathrm H}
\le
\left\|S^{1/4}O_i^{\mathrm H}S^{1/4}\right\|_2
\sqrt{b_i^{\mathrm{PGM}}}
\le
\sqrt{b_i^{\mathrm{PGM}}}.
\end{align}
When equality holds in the binary PGM square law, both ends of the chain are equal to $b_i^{\mathrm H}>0$.
Hence, both inequalities are equalities, and we obtain
\begin{align}
\left\|S^{1/4}O_i^{\mathrm H}S^{1/4}\right\|_2=1.
\end{align}
By the equality condition for the Cauchy--Schwarz inequality (Appendix~\ref{app:norms}), there also exists a constant $c_i>0$ such that
\begin{align}
S^{1/4}O_i^{\mathrm H}S^{1/4}
=
c_i
S^{-1/4}\Delta_iS^{-1/4}.
\label{eq:square-law-cs-equality}
\end{align}
Under equality, $\sqrt{b_i^{\mathrm{PGM}}}=b_i^{\mathrm H}>0$.
Taking the Hilbert--Schmidt norm of both sides of Eq.~\eqref{eq:square-law-cs-equality} gives $1=c_i\sqrt{b_i^{\mathrm{PGM}}}$.
Thus, $c_i=1/b_i^{\mathrm H}$, and
\begin{align}
S^{1/4}O_i^{\mathrm H}S^{1/4}
=
\frac1{b_i^{\mathrm H}}
S^{-1/4}\Delta_iS^{-1/4}.
\end{align}
Multiplying both sides by $S^{-1/4}$ on the left and on the right gives the following identities on $\mathcal H_S$:
\begin{align}
O_i^{\mathrm{PGM}}
=
S^{-1/2}\Delta_iS^{-1/2}
=
b_i^{\mathrm H}O_i^{\mathrm H}.
\end{align}

We next examine the conditions imposed by $\|S^{1/4}O_i^{\mathrm H}S^{1/4}\|_2=1$.
The chain of inequalities used to bound this norm in the previous subsection becomes
\begin{align}
1
=
\operatorname{Tr}\!\left(
O_i^{\mathrm H}S^{1/2}O_i^{\mathrm H}S^{1/2}
\right)
\le
\operatorname{Tr}\!\left((O_i^{\mathrm H})^2S\right)
\le
\operatorname{Tr}S
=
1.
\end{align}
Thus, both inequalities are equalities.
Equality in the first inequality and Eq.~\eqref{eq:app-commutator-trace-identity} give
\begin{align}
0
=
\operatorname{Tr}\!\left((O_i^{\mathrm H})^2S\right)
-
\operatorname{Tr}\!\left(
O_i^{\mathrm H}S^{1/2}O_i^{\mathrm H}S^{1/2}
\right)
=
\frac12
\|[O_i^{\mathrm H},S^{1/2}]\|_2^2.
\end{align}
It follows that $[O_i^{\mathrm H},S^{1/2}]=0$, which is equivalent to $[O_i^{\mathrm H},S]=0$.
Thus, the Helstrom observable commutes with the average state.
Equality in the second inequality gives
\begin{align}
\operatorname{Tr}\!\left[
\left(I-(O_i^{\mathrm H})^2\right)S
\right]=0.
\end{align}
Since $I-(O_i^{\mathrm H})^2\succeq0$, we have
\begin{align}
\left\|
\left(I-(O_i^{\mathrm H})^2\right)^{1/2}S^{1/2}
\right\|_2^2=0.
\end{align}
Therefore, $(O_i^{\mathrm H})^2=I_{\mathcal H_S}$ on $\mathcal H_S$.

\section{Derivation of the Optimality Chain}
\label{app:qrac-optimality-chain-derivation}

We give the intermediate bounds leading to the optimality chain in Eq.~\eqref{eq:full-optimality-chain}, using the optimality of the Helstrom measurement, norm duality, the Cauchy--Schwarz inequality, and the binary PGM square law.

We first bound the average bias for each bit of a fixed strategy.
By norm duality and $\|O_i\|_\infty\le1$, we have
\begin{align}
|b_i|
=
|\operatorname{Tr}(\Delta_iO_i)|
\le
\|\Delta_i\|_1\|O_i\|_\infty
\le
b_i^{\mathrm H}.
\end{align}
It follows that the average bias over all bits satisfies
\begin{align}
|\bar b|
=
\left|\frac1n\sum_{i=1}^n b_i\right|
\le
\frac1n\sum_{i=1}^n |b_i|
\le
\frac1n\sum_{i=1}^n b_i^{\mathrm H}.
\end{align}
Squaring this inequality and applying the Cauchy--Schwarz inequality gives
\begin{align}
\left(
\frac1n
\sum_{i=1}^n
b_i^{\mathrm H}
\right)^2
\le
\frac1n
\sum_{i=1}^n
\left(
b_i^{\mathrm H}
\right)^2.
\end{align}
The binary PGM square law in Eq.~\eqref{eq:binary-pgm-square-law} implies
\begin{align}
\frac1n
\sum_{i=1}^n
\left(
b_i^{\mathrm H}
\right)^2
\le
\frac1n
\sum_{i=1}^n
b_i^{\mathrm{PGM}}.
\end{align}
Combining these bounds with the upper bound on the average PGM bias in Eq.~\eqref{eq:average-pgm-beta-bound} yields the optimality chain in Eq.~\eqref{eq:full-optimality-chain}.

\section{Continuous Families of Inequivalent Optimal
$(n,n-2)$-QRACs}
\label{app:nonrigidity_n_minus_two}

In this appendix, we extend the $(n,n-2)$-QRAC construction of Akibue et al.\ \cite{akibue2026} to more general angle configurations.
Their construction uses the equally spaced angles $\theta_i=\pi(i-1)/n$.
We state the condition for the construction explicitly as $\sum_i e^{2i\theta_i}=0$ and show that every resulting strategy attains the optimal average bias and produces the identical readout statistics in Eq.~\eqref{eq:nm2-identical-readout}.
We then use an invariant derived from the inner products between state vectors to show that, for every $n\ge4$, there exists a continuous family of pairwise inequivalent optimal strategies.
Throughout this appendix, let $N:=2^n$, $d_2:=2^{n-2}$, and $\beta_2:=\sqrt{1-2/n}$.

\subsection{Construction from Angle Configurations}

Suppose that the angle sequence $\boldsymbol\theta=(\theta_1,\ldots,\theta_n)$ satisfies
\begin{align}
\sum_{i=1}^n e^{2i\theta_i}&=0.
\label{eq:nm2-angle-condition}
\end{align}
We define the coefficients $c_i$ and $s_i$ by
\begin{align}
c_i&:=\sqrt{\frac2n}\cos\theta_i,\quad
s_i:=\sqrt{\frac2n}\sin\theta_i.
\end{align}
Equation~\eqref{eq:nm2-angle-condition} then gives
\begin{align}
\sum_i c_i^2&=\sum_i s_i^2=1,
\quad
\sum_i c_is_i=0.
\label{eq:nm2-coefficient-relations}
\end{align}

We use the Clifford generators $T_i$ from Section~\ref{subsec:canonical_qrac} and the operator $C:=Z_1Z_2\cdots Z_n$, which represents parity in the computational basis.
We have $C=C^\dagger$ and $C^2=I_N$.
Since each $T_i$ flips one bit, $CT_i=-T_iC$.
Define
\begin{align}
L_1&:=\sum_i c_iT_i,
\quad
L_2:=\sum_i s_iT_i.
\end{align}
The Clifford anticommutation relations and Eq.~\eqref{eq:nm2-coefficient-relations} give
\begin{align}
L_1^2&=L_2^2=I_N,
\quad
L_1L_2=-L_2L_1.
\end{align}

Define $Q_1:=L_1$ and $Q_2:=iL_2C$.
Then $Q_a^\dagger=Q_a$ and $Q_a^2=I_N$ for $a\in\{1,2\}$, and $[Q_1,Q_2]=0$.
Thus, the orthogonal projector onto the common $+1$ eigenspace of $Q_1$ and $Q_2$ is
\begin{align}
P_{\boldsymbol\theta}
&:=\frac14(I_N+Q_1)(I_N+Q_2).
\label{eq:nm2-projector}
\end{align}
Each term in $Q_1$ and $Q_2$ flips one bit in the computational basis, so both operators have zero diagonal entries.
We can also expand $L_1L_2$ as
\begin{align}
L_1L_2
&=\sum_{i<j}(c_is_j-c_js_i)T_iT_j.
\label{eq:nm2-bivector-expansion}
\end{align}
This expansion shows that $Q_1Q_2=iL_1L_2C$ contains only terms that flip two bits.
Therefore, the diagonal entries of $P_{\boldsymbol\theta}$ are
\begin{align}
\langle x|P_{\boldsymbol\theta}|x\rangle
&=\frac14.
\end{align}
It follows that the projector has rank
\begin{align}
\operatorname{rank}P_{\boldsymbol\theta}
&=\operatorname{Tr}P_{\boldsymbol\theta}
=\sum_{x\in\{0,1\}^n}
  \langle x|P_{\boldsymbol\theta}|x\rangle
=\frac N4=d_2.
\end{align}
Let $\mathcal H_{\boldsymbol\theta}$ be the eigenspace of this projector with eigenvalue $1$.
We define the code states by
\begin{align}
|\psi_x^{\boldsymbol\theta}\rangle
&:=2P_{\boldsymbol\theta}|x\rangle,\quad
\rho_x^{\boldsymbol\theta}
:=|\psi_x^{\boldsymbol\theta}\rangle
  \langle\psi_x^{\boldsymbol\theta}|.
\label{eq:nm2-code-states}
\end{align}
Each state vector is normalized.
Since $\dim\mathcal H_{\boldsymbol\theta}=d_2=2^{n-2}$, these code states can be realized on $n-2$ qubits.
Their sum is
\begin{align}
\sum_x\rho_x^{\boldsymbol\theta}
&=4P_{\boldsymbol\theta}.
\end{align}
Thus, the average state on the code space is
\begin{align}
\frac1N\sum_x\rho_x^{\boldsymbol\theta}
&=\frac1{d_2}I_{\mathcal H_{\boldsymbol\theta}}.
\end{align}

\subsection{Bit Measurements and Optimality}

Let $D_i$ be the bit-sign operator defined in Eq.~\eqref{eq:canonical-Di}.
In the calculation below, write $P:=P_{\boldsymbol\theta}$.
The operator $D_i$ commutes with $C$ and satisfies
\begin{align}
D_iT_jD_i&=
\begin{cases}
-T_i,&j=i,\\
T_j,&j\ne i.
\end{cases}
\end{align}
Conjugating $Q_1$ and $Q_2$ by $D_i$ therefore gives
\begin{align}
D_iQ_1D_i&=Q_1-2c_iT_i,\quad
D_iQ_2D_i=Q_2-2s_i\,iT_iC.
\label{eq:nm2-conjugated-reflections}
\end{align}

We have $Q_1P=Q_2P=P$ and the anticommutator identities
\begin{align}
Q_1T_i+T_iQ_1&=2c_iI_N,\quad
Q_2(iT_iC)+(iT_iC)Q_2=2s_iI_N.
\end{align}
These identities give
\begin{align}
PT_iP&=c_iP,
\quad
P(iT_iC)P=s_iP.
\label{eq:nm2-compressed-components}
\end{align}
Since $C$ anticommutes with $Q_1$, we also have $PCP=0$.
Equations~\eqref{eq:nm2-projector} and \eqref{eq:nm2-conjugated-reflections} give
\begin{align}
D_iPD_i
&=\frac14
  (I_N+Q_1-2c_iT_i)
  (I_N+Q_2-2s_i\,iT_iC).
\end{align}
We multiply this expression by $P$ on the left and on the right.
By Eq.~\eqref{eq:nm2-compressed-components}, the terms linear in the two conjugated operators give $(1-2c_i^2)P$ and $(1-2s_i^2)P$, respectively.
In the product term, the cross term vanishes because $PCP=0$, giving
\begin{align}
&P(Q_1-2c_iT_i)
   (Q_2-2s_i\,iT_iC)P=(1-2c_i^2-2s_i^2)P.
\end{align}
Therefore, the square of the compressed operator is
\begin{align}
(PD_iP)^2
&=P(D_iPD_i)P=(1-c_i^2-s_i^2)P
=\left(1-\frac2n\right)P
=\beta_2^2P.
\label{eq:nm2-compression-square}
\end{align}

We define the observable and the binary POVM on the code space by
\begin{align}
O_i^{\boldsymbol\theta}
&:=\left.
  \beta_2^{-1}P_{\boldsymbol\theta}
  D_iP_{\boldsymbol\theta}
  \right|_{\mathcal H_{\boldsymbol\theta}},\\
M_{y|i}^{\boldsymbol\theta}
&:=\frac12
  \left(I_{\mathcal H_{\boldsymbol\theta}}
       +(-1)^yO_i^{\boldsymbol\theta}\right),
\qquad y\in\{0,1\}.
\end{align}
The observable $O_i^{\boldsymbol\theta}$ is Hermitian, and Eq.~\eqref{eq:nm2-compression-square} gives $(O_i^{\boldsymbol\theta})^2=I_{\mathcal H_{\boldsymbol\theta}}$.
The bit operator on the code space is
\begin{align}
\Delta_i^{\boldsymbol\theta}
&:=\frac1N\sum_x\chi_i(x)\rho_x^{\boldsymbol\theta}
=\left.\frac4N
  P_{\boldsymbol\theta}D_iP_{\boldsymbol\theta}
  \right|_{\mathcal H_{\boldsymbol\theta}}
=\frac{\beta_2}{d_2}O_i^{\boldsymbol\theta}.
\end{align}
Thus, the average bias for each bit is
\begin{align}
b_i^{\boldsymbol\theta}
&=\operatorname{Tr}
  \left(\Delta_i^{\boldsymbol\theta}
        O_i^{\boldsymbol\theta}\right)
=\beta_2,
\qquad \forall i\in[n].
\end{align}
The average bias over all bits is therefore
\begin{align}
\bar b^{\boldsymbol\theta}
&=\sqrt{1-\frac2n}.
\end{align}
This matches the upper bound of Tan and Jafar \cite{tan2026} for $(n,n-2)$-QRACs, so the constructed strategy is optimal.

\subsection{Readout Statistics and Inequivalence}

We first compute the overlaps at Hamming distance $2$, which enter both the readout statistics and our equivalence invariant.
Equation~\eqref{eq:nm2-code-states} gives
\begin{align}
\langle\psi_x^{\boldsymbol\theta}
|\psi_y^{\boldsymbol\theta}\rangle
&=4\langle x|P_{\boldsymbol\theta}|y\rangle.
\end{align}
When $y=x\oplus e_i\oplus e_j$ with $i\ne j$, only $Q_1Q_2=iL_1L_2C$ contributes to the matrix element in Eq.~\eqref{eq:nm2-projector}.
Using Eq.~\eqref{eq:nm2-bivector-expansion} and the fact that the corresponding matrix element of $T_iT_jC$ has magnitude $1$, we obtain
\begin{align}
\left|
\langle\psi_x^{\boldsymbol\theta}
|\psi_{x\oplus e_i\oplus e_j}^{\boldsymbol\theta}\rangle
\right|^2
&=\frac4{n^2}\sin^2(\theta_i-\theta_j).
\label{eq:nm2-distance-two-overlap}
\end{align}

We now calculate the readout statistics of each strategy.
Since the average state is $I_{\mathcal H_{\boldsymbol\theta}}/d_2$ and $N=4d_2$, the effects of the full PGM are $M_z^{\mathrm{PGM}}=\rho_z^{\boldsymbol\theta}/4$.
The transition probabilities are therefore
\begin{align*}
T_{xz}
&=\frac14
  \bigl|\langle\psi_x^{\boldsymbol\theta}
  |\psi_z^{\boldsymbol\theta}\rangle\bigr|^2.
\end{align*}
For $z=x\oplus e_i$, the contributions to the matrix element of $4P_{\boldsymbol\theta}$ come from $Q_1$ and $Q_2$.
The contribution from $Q_1$ is real with magnitude $|c_i|$, and the contribution from $Q_2$ is purely imaginary with magnitude $|s_i|$.
Hence, the squared magnitude of the overlap along this edge is $c_i^2+s_i^2=2/n$.
Each term in $4P_{\boldsymbol\theta}=I+Q_1+Q_2+Q_1Q_2$ flips at most two bits, so the transition probability is zero at Hamming distance $3$ or greater.
Thus, for input $x$, an error in the $i$th bit of the PGM output $Z$ can occur only when $Z=x\oplus e_i$ or $Z=x\oplus e_i\oplus e_j$ with $j\ne i$.
The angle condition \eqref{eq:nm2-angle-condition} gives
\begin{align*}
\sum_{j=1}^n\sin^2(\theta_i-\theta_j)
&=\frac n2-\frac12\operatorname{Re}
  \left(e^{2i\theta_i}\sum_{j=1}^n e^{-2i\theta_j}\right)
=\frac n2.
\end{align*}
Using this identity and Eq.~\eqref{eq:nm2-distance-two-overlap}, we obtain the error probability for the $i$th bit:
\begin{align*}
\Pr(Z_i\ne x_i\mid X=x)
&=\frac14\left(
  \frac2n+\frac4{n^2}\sum_{j\ne i}\sin^2(\theta_i-\theta_j)
  \right)
=\frac1n.
\end{align*}
On the code space, the observable obtained by coarse-graining the full PGM according to the $i$th bit is
\begin{align*}
O_i^{\mathrm{PGM}}
&=\frac14\sum_z\chi_i(z)\rho_z^{\boldsymbol\theta}
=P_{\boldsymbol\theta}D_iP_{\boldsymbol\theta}
=\beta_2 O_i^{\boldsymbol\theta}.
\end{align*}
Bob's bit observable therefore satisfies the following identity for each $x$ and $i$.
\begin{align*}
\chi_i(x)\operatorname{Tr}
  (\rho_x^{\boldsymbol\theta}O_i^{\boldsymbol\theta})
&=\frac{1-2\Pr(Z_i\ne x_i\mid X=x)}{\beta_2}
=\beta_2.
\end{align*}
The definition of the binary POVM $M_{y|i}^{\boldsymbol\theta}$ then gives Eq.~\eqref{eq:nm2-identical-readout}.

To show that two constructions are inequivalent, we compare the squared magnitudes of the inner products between state vectors corresponding to inputs at Hamming distance $2$.
We collect the values for all pairs of directions, including repetitions, in the multiset
\begin{align}
\mathcal V(\boldsymbol\theta)
&:=
\left\{\!\left\{
\frac4{n^2}\sin^2(\theta_i-\theta_j)
:\ 1\le i<j\le n
\right\}\!\right\}.
\label{eq:nm2-overlap-invariant}
\end{align}
This multiset is invariant under the strategy equivalence transformations in Subsection~\ref{subsec:equivalence}.
A common unitary or antiunitary transformation and changes to the phases of the state vectors preserve the magnitudes of their inner products.
Bit permutations only reorder the pairs of directions $(i,j)$, and bit flips preserve Hamming distance.
The value in Eq.~\eqref{eq:nm2-distance-two-overlap} is also independent of the starting vertex $x$.
Thus, two constructions with different multisets $\mathcal V$ are inequivalent.

Below, we use the sum of the squares of the values in $\mathcal V$:
\begin{align}
F(\boldsymbol\theta)
&:=
\sum_{i<j}
\left[
\frac4{n^2}\sin^2(\theta_i-\theta_j)
\right]^2.
\label{eq:nm2-scalar-invariant}
\end{align}
Since strategy equivalence transformations preserve $\mathcal V$, they also preserve $F$.
Thus, two constructions with different values of $F$ are inequivalent.
Using $\sin^4u=(3-4\cos(2u)+\cos(4u))/8$ and the angle condition \eqref{eq:nm2-angle-condition} to simplify the sum gives
\begin{align}
F(\boldsymbol\theta)
&=
\frac{
3n^2+\left|\sum_i e^{4i\theta_i}\right|^2
}{n^4}.
\end{align}

\paragraph{Even $n\ge4$}

Let $n=4+2m$ with $m\ge0$ and define the family of angles by
\begin{align}
\boldsymbol\theta^{(n)}(t)
&=
\left(
0,\frac\pi2,t,t+\frac\pi2,
\underbrace{0,\frac\pi2,\ldots,0,\frac\pi2}_{m\text{ pairs}}
\right),
\qquad 0<t<\frac\pi4.
\label{eq:nm2-even-angle-family}
\end{align}
For each pair $(\alpha,\alpha+\pi/2)$, we have $e^{2i\alpha}+e^{2i(\alpha+\pi/2)}=0$.
Thus, Eq.~\eqref{eq:nm2-angle-condition} holds, and every $t$ in the stated interval gives an optimal strategy.

For this family of angles, the invariant is
\begin{align}
F(\boldsymbol\theta^{(n)}(t))
&=
\frac{
3n^2+
4\bigl((m+1)^2+1+2(m+1)\cos(4t)\bigr)
}{n^4}.
\end{align}
Since $\cos(4t)$ is strictly decreasing on $0<t<\pi/4$, so is $F$.
Thus, strategies corresponding to distinct values of $t$ are inequivalent.

\paragraph{Odd $n\ge5$}

Let $n=5+2m$ with $m\ge0$, and take
\begin{align}
\frac\pi3<a<\arccos\frac25,
\qquad
b(a):=\arccos\!\left(\cos a+\frac12\right).
\end{align}
We define the family of angles by
\begin{align}
\boldsymbol\theta^{(n)}(a)
&=
\left(
0,\frac a2,-\frac a2,
\frac{\pi+b(a)}2,\frac{\pi-b(a)}2,
\underbrace{0,\frac\pi2,\ldots,0,\frac\pi2}_{m\text{ pairs}}
\right).
\label{eq:nm2-odd-angle-family}
\end{align}
For this family, we have
\begin{align}
\sum_i e^{2i\theta_i}
&=1+2\cos a-2\cos b(a)
=0.
\end{align}
Thus, every $a$ in the stated interval gives an optimal strategy.
We also have
\begin{align}
\sum_i e^{4i\theta_i}
&=2m+8\cos^2a+4\cos a-2
=:g_m(a).
\end{align}
On the chosen interval, $2/5<\cos a<1/2$, so
\begin{align}
g_m(a)&>2m+\frac{22}{25}>0,\\
g_m'(a)&=-(16\cos a+4)\sin a<0.
\end{align}
Consequently, the invariant
\begin{align}
F(\boldsymbol\theta^{(n)}(a))
&=\frac{3n^2+g_m(a)^2}{n^4}
\end{align}
is strictly decreasing in $a$.
Distinct values of $a$ therefore give inequivalent strategies.

Together with the even-$n$ construction, this completes the proof of
Theorem~\ref{thm:nm2-identical-statistics}.

\bibliographystyle{quantum}
\bibliography{rigidity}

\end{document}